\documentclass[a4paper,11pt]{article}
\pdfoutput = 1
\usepackage{jheppub}
\usepackage{amsmath,amssymb,amscd,braket,amsfonts}
\usepackage{color}
\usepackage[dvipsnames]{xcolor}
\usepackage{graphicx}
\usepackage{slashed}
\usepackage{amsthm}
\usepackage{mathtools}

\DeclarePairedDelimiter\floor{\lfloor}{\rfloor}

\usepackage{tikz}
\usetikzlibrary{decorations.markings}
\usetikzlibrary{shapes.geometric}
\usetikzlibrary{arrows.meta,positioning,calc}
\usetikzlibrary{decorations.pathmorphing}

\definecolor{flowline}{RGB}{124,153,168}
\definecolor{antivortexblue}{RGB}{29,93,176}
\definecolor{vortexred}{RGB}{188,49,51}
\definecolor{magnusgreen}{RGB}{19,101,101}
\definecolor{pairbrown}{RGB}{147,82,37}
\definecolor{velocityviolet}{RGB}{92,75,129}
\definecolor{diagramink}{RGB}{38,47,57}

\newcommand{\streamprofile}[1]{%
  \gdef\leftpoints{}\gdef\rightpoints{}%
  \foreach \height [count=\i from 0] in {#1}{%
    \pgfmathtruncatemacro{\xx}{182*\i}%
    \xdef\rightpoints{\rightpoints ({\xx/1000},\height)}%
    \ifnum\i>0
      \xdef\leftpoints{({-\xx/1000},\height)\leftpoints}%
    \fi
  }%
  \edef\plotstream{\noexpand\draw[streamline] plot[smooth,tension=.55]
    coordinates {\leftpoints\rightpoints};}%
  \plotstream
}

\def\p{\partial}
\def\({\left(}
\def\){\right)}
\def\[{\left[}
\def\]{\right]}
\def\vev{\langle\mathcal{O}\rangle}

\newcommand{\bea}{\begin{eqnarray}}
\newcommand{\eea}{\end{eqnarray}}
\newcommand{\be}{\begin{equation}}
\newcommand{\ee}{\end{equation}}
\newcommand{\ba}{\begin{align}}
\newcommand{\ea}{\end{align}}

\newcommand{\nn}{\notag \\}

\title{
Critical phenomena in flowing holographic superfluids
}
\date{2026}

\author[a]{Javier Carballo,}
\emailAdd{j.carballo@soton.ac.uk}

\author[b]{Christiana Pantelidou,}
\emailAdd{christiana.pantelidou@ucd.ie}

\author[a]{and Benjamin Withers}
\emailAdd{b.s.withers@soton.ac.uk}

\affiliation[a]{Mathematical Sciences and STAG Research Centre, University of Southampton, Highfield, Southampton SO17 1BJ, UK}
\affiliation[b]{School of Mathematics and Statistics, University College Dublin, Belfield, Dublin 4, Ireland}

\abstract{
We show that holographic superfluids at finite superflow exhibit dynamical critical phenomena mediated by a vortex--antivortex bound state. This is a holographic realisation of the Jones-Roberts soliton that has recently been observed in Bose-Einstein condensates and paraxial quantum fluids of light. We perturb a holographic superfluid with an amplitude $A$. When $A<A_*$ the system returns to its original state, while when $A>A_*$ a dynamical vortex--antivortex pair is formed and the system settles down to a configuration with reduced superflow. Near $A_*$ the perturbed system approaches an edge state corresponding to a stationary vortex--antivortex pair, which lingers for a time scaling as $-\log|A-A_*|$. We construct the stationary edge state directly, compute its critical exponent, and provide evidence that it is universal across different perturbation families.
}

\begin{document}
\maketitle

\section{Introduction}
\label{sec:intro}
Physical systems in nature typically undergo external disturbances that drive them outside of thermodynamic equilibrium. When dissipation is present, they ultimately relax back to their original configuration or to a new state. Understanding the mechanisms under which this process takes place is thus a crucial step in characterising important phenomena in dissipative systems, such as their stability and thermalisation.

Turbulence in fluid mechanics is a paradigmatic example of far-from-equilibrium phenomena that still eludes a complete predictive theoretical description to this day. Historically, linear response analysis in viscous parallel shear flows was not enough to accurately characterise the transition from laminar to turbulent states observed in experiments \cite{Trefethen1993}. As an example, the plane-Poiseuille solution to Navier-Stokes is known to exhibit a linear instability at a critical Reynolds number $Re=5772.22$ \cite{Orszag1971AccurateSO}, but turbulence is developed at much lower values of $Re$ in experiments. Despite results in linear non-modal dynamics hinting at a subcritical transition \cite{Reddy93, Gustavsson_1991, Henningson_Lundbladh_Johansson_1993, ButlerFarrell, Reddy_Henningson_1993, Trefethen1993}, turbulence is an inherently nonlinear phenomenon: the full Navier-Stokes equations must be solved in order to describe it. This example underscores the importance of distinguishing between the linear and nonlinear stability of a system. A linearly stable state, i.e. stable under infinitesimally small disturbances, might still be unstable when subjected to finite-amplitude perturbations.

Here we are interested in the far-from-equilibrium dynamics of holographic superfluids at finite superflow velocity \cite{Hartnoll:2008vx, Hartnoll:2008kx,Basu:2008st,Herzog:2008he}. Superfluidity is a frictionless macroscopic quantum phase of matter that arises when a bosonic operator condenses below a critical temperature, spontaneously breaking a global $U(1)$ symmetry. At large enough superflow, Landau demonstrated that exciting quasiparticles becomes energetically preferred, hence breaking down superfluidity \cite{PhysRev.60.356}. However, similarly to the fluid mechanics example above, it is well-known that superfluids can dissipate energy below Landau's critical velocity through the nucleation of topological defects known as quantised vortices \cite{FEYNMAN195517,Langer_Fisher,Neely_Samson,Varoquaux}. 

In this context, AdS/CFT \cite{Maldacena:1997re,Witten:1998qj} provides access to a complete description of finite temperature strongly coupled superfluids, where the gravitational duals of the normal and superfluid components in the Tisza-Landau two-fluid model correspond to a charged black brane in AdS and a condensed charged scalar field outside of its horizon, respectively. Since their seminal works \cite{Hartnoll:2008vx,Hartnoll:2008kx}, holographic superfluids have been studied extensively \cite{Basu:2008st,Herzog:2008he,Albash:2009iq,Montull:2009fe,Keranen:2009vi,Keranen:2009ss,Keranen:2009re,Herzog:2010vz,Sonner:2010yx,Arean:2010zw,Arean:2010wu,Keranen:2010sx,Herzog:2011ec,Bhattacharya:2011eea,Bhattacharya:2011tra,Adams:2012pj,Amado:2013aea,Dias:2013bwa,Sonner:2014tca,Ewerz:2014tua,Guo:2018mip,Gao:2019baf,Li:2019swh,Li:2020omw,Lan:2020kwn,Wittmer:2020mnm,Yang:2021ssm,Yan:2022jfc,Flory:2022uzp,Gouteraux:2022qix,Yang:2023vxz,Wang:2023blh,Lan:2023gyc,Arean:2023nnn,Cao:2024irr,2026SCPMA..6921011Y,Wittmer:2024ifm,An:2024ctq,lw69-gp12,Jin:2026lzp,Yan:2026yrv,Ge:2026nyg,An:2026bcw,An:2026bnx}, unveiling aspects of their nonlinear structures, instabilities, hydrodynamic description, non-thermal fixed points, dynamical phase transitions and turbulence, among others.

In this paper, we uncover novel dynamical critical phenomena arising when a linearly stable two-dimensional holographic superfluid at finite superflow is subjected to localised perturbations. In particular, working in the probe limit where the normal component is a non-fluctuating thermal bath (the black brane spacetime is fixed in its gravitational dual), we find there exists a critical amplitude of the perturbation, $A=A_*$, which governs the dynamical response of the system. For $A<A_*$, the perturbation is dissipated into sound waves and the superfluid returns to its original superflow configuration. On the other hand, for $A>A_*$, a vortex--antivortex pair is launched along the direction of the flow drifting apart and, due to periodic boundary conditions, they annihilate taking the system to a lower superflow state. When $A \approx A_*$, an intermediate localised structure between both outcomes lingers for a time scaling with $\tau(A) \sim -\log|A-A_*|$, which consists of an unstable vortex--antivortex bound state. Inspired by the fluid mechanics literature on the onset of turbulence (see for instance \cite{Skufca:2006,Schneider:2007,Khapko_2016, Kerswell_nonlinear_nonmodal}), we dub this critical solution an \emph{edge state}: a point in phase space with one single unstable direction that separates two equilibrium configurations of the superfluid at different superflow velocities.

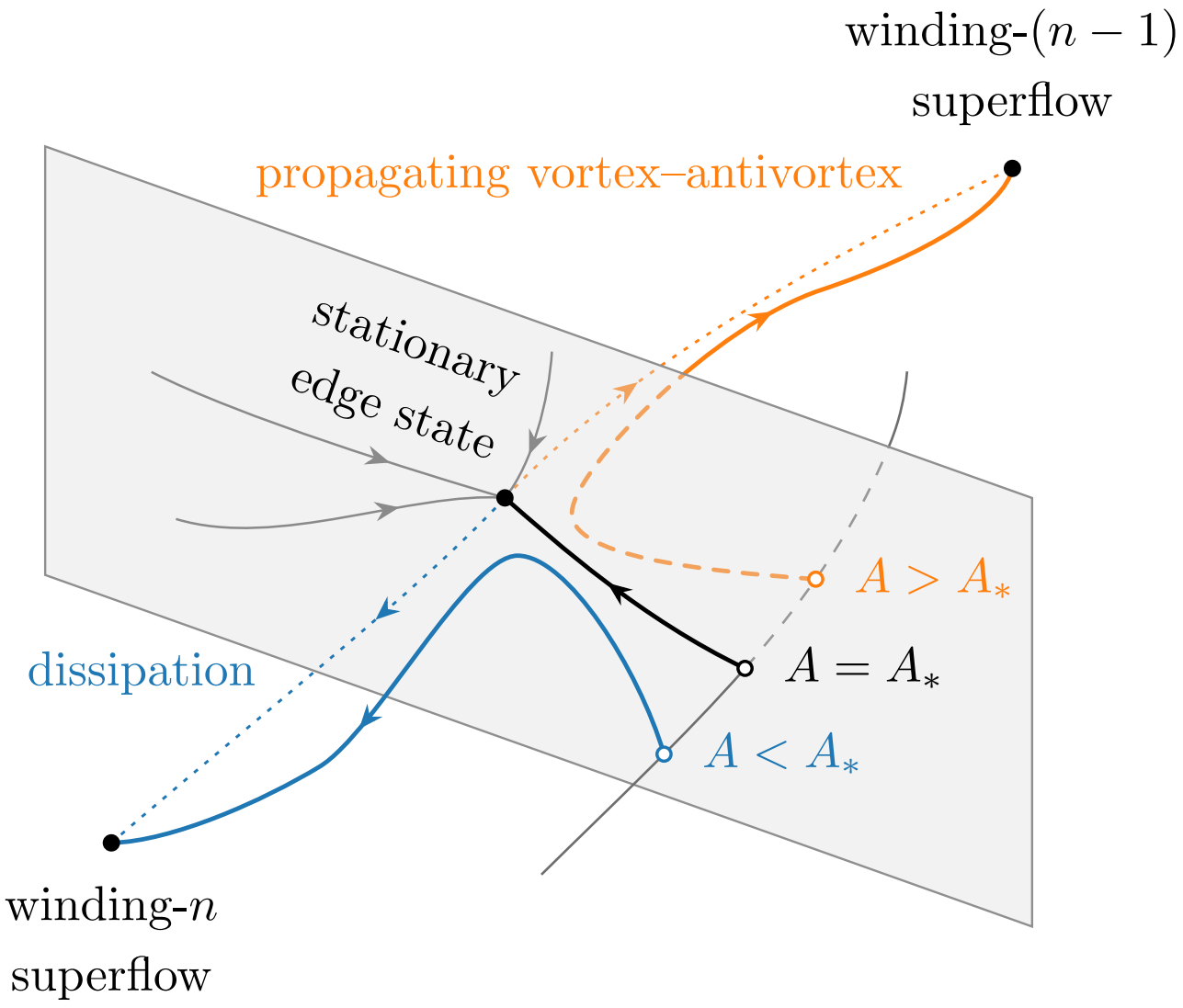
\begin{figure}[t!]
  \centering
  \definecolor{edgedispersive}{HTML}{1F77B4}
  \definecolor{edgevortex}{HTML}{FF7F0E}
  \begin{tikzpicture}[
    x={(-0.50cm,-0.54cm)}, y={(0.87cm,-0.31cm)}, z={(0cm,0.78cm)},
    scale=0.845,
    every node/.style={font=\small,align=center},
    surface/.style={draw=black!44,fill=black!13,fill opacity=0.38,line width=0.45pt},
    trajectory/.style={line width=0.90pt,line cap=round},
    flow arrow/.style={
      postaction={decorate},
      decoration={markings,mark=at position #1 with
        {\arrow{Stealth[length=5pt,width=4pt]}}}
    },
    stable flow/.style={black!46,line width=0.48pt,flow arrow=0.68},
    unstable branch/.style={line width=0.55pt,dash pattern=on 1pt off 1.8pt},
    family/.style={black!57,line width=0.50pt}
  ]
    \coordinate (edge) at (0,0,0);
    \coordinate (winding n) at (5.45,-0.72,-0.28);
    \coordinate (winding n minus one) at (-5.65,1.72,0.37);

    \path (2.25,1.65,-1.90)
      .. controls (0.75,2.21,-1.15) and (-0.75,2.68,-0.70) .. (-2.25,2.48,0.03)
      coordinate[pos=0.29] (subcritical)
      coordinate[pos=0.50] (critical)
      coordinate[pos=0.71] (supercritical);

    \def\manifoldOutline{(0,-4.50,2.05) -- (0,5.16,2.05) -- (0,5.16,-2.63)
      -- (0,-4.50,-2.63) -- cycle}
    \def\rearFamily{(critical)
      .. controls (-0.75,2.5125,-0.63) and (-1.50,2.58,-0.335) .. (-2.25,2.48,0.03)
      .. controls (-2.46,2.452,0.1322) and (-2.64,2.395,0.22) .. (-2.83,2.31,0.34)}
    \def\rearTrajectory{(supercritical)
      .. controls (-0.69,1.49,-0.68) and (-0.23,0.49,-0.60) .. (-0.48,0.38,-0.33)
      .. controls (-0.73,0.27,-0.06) and (-2.65,0.53,0.26) .. (-3.43,1.12,0.34)
      .. controls (-4.21,1.71,0.42) and (-5.22,1.89,0.32) .. (winding n minus one)}
    \def\rearBranch{(edge)
      .. controls (-1.32,0,0) and (-3.10,0.40,0.15) .. (winding n minus one)}
    \def\frontBranch{(edge)
      .. controls (1.50,0,0) and (3.60,-0.25,0.10) .. (winding n)}

    \begin{scope}[even odd rule]
      \clip[overlay] (-8cm,-7cm) rectangle (8cm,7cm) \manifoldOutline;
      \draw[family] \rearFamily;
      \draw[trajectory,edgevortex,flow arrow=0.66] \rearTrajectory;
    \end{scope}
    \begin{scope}
      \clip \manifoldOutline;
      \draw[family,dashed] \rearFamily;
      \draw[trajectory,edgevortex,dashed,flow arrow=0.66] \rearTrajectory;
    \end{scope}
    \draw[unstable branch,edgevortex,flow arrow=0.29] \rearBranch;
    \path[surface] \manifoldOutline;

    \draw[stable flow] (0,-3.46,0.00)
      .. controls (0,-2.60,-0.15) and (0,-0.86,-0.06) .. (edge);
    \draw[stable flow] (0,-3.22,-1.51)
      .. controls (0,-2.22,-1.45) and (0,-0.92,-0.29) .. (edge);
    \draw[stable flow] (0,0.46,1.78)
      .. controls (0,0.43,1.24) and (0,0.27,0.48) .. (edge);
    \draw[trajectory,flow arrow=0.55]
      (critical) .. controls (0,1.34,-0.79) and (0,0.52,-0.30) .. (edge);

    \draw[family] (2.25,1.65,-1.90)
      .. controls (1.50,1.93,-1.525) and (0.75,2.1875,-1.225) .. (critical);
    \draw[unstable branch,edgedispersive,flow arrow=0.34] \frontBranch;
    \draw[trajectory,edgedispersive,flow arrow=0.64] (subcritical)
      .. controls (0.75,1.74,-0.66) and (0.28,0.77,-0.13) .. (0.55,0.44,-0.075)
      .. controls (0.82,0.11,-0.02) and (2.61,0.23,-0.67) .. (3.30,0.08,-0.62)
      .. controls (3.99,-0.07,-0.57) and (5.00,-0.38,-0.44) .. (winding n);

    \foreach \state/\colour in {subcritical/edgedispersive,critical/black,supercritical/edgevortex}
      \draw[draw=\colour,fill=white,line width=0.65pt] (\state) circle[radius=1.7pt];
    \node[right=4pt,text=edgedispersive] at (subcritical) {$A<A_\ast$};
    \node[right=4pt] at (critical) {$A=A_\ast$};
    \node[right=4pt,text=edgevortex] at (supercritical) {$A>A_\ast$};

    \foreach \state in {edge,winding n,winding n minus one}
      \fill (\state) circle[radius=2.1pt];
    \path (0,-1,0) -- (edge)
      node[at end,sloped,above left=0.5pt and 1.5pt] {stationary\\edge state};
    \node[below=5pt] at (winding n) {winding-$n$\\superflow};
    \node[above=5pt] at (winding n minus one) {winding-$(n-1)$\\superflow};
    \path \frontBranch
      node[pos=0.73,above left=5pt and 1pt,xshift=9pt,text=edgedispersive] {dissipation};
    \path \rearBranch
      node[pos=0.75,above left=10pt and 1pt,xshift=21pt,text=edgevortex] {propagating vortex--antivortex};
  \end{tikzpicture}
  \caption{Schematic diagram of the role of the stationary edge state we find in holographic superfluids at finite superflow velocity subjected to an external perturbation of amplitude $A$. In phase space, the edge state lives on a codimension-1 manifold of stable directions. The configuration perturbed with the critical amplitude $A=A_*$ lies inside this manifold, thus the system settles down to the edge state. For $A<A_*$, it follows the single unstable direction along the dissipation path back to the winding-$n$ superflow. When $A>A_*$, instead, it produces a propagating vortex--antivortex pair which annihilates taking the system to a winding-$(n-1)$ superflow.}
  \label{fig:edge_phase_space}
\end{figure}

Firstly, we track the edge state dynamically using a bisection algorithm in $A$, and extract the critical exponent, $\lambda$, describing its lifetime $\tau(A)=-1/\lambda \log|A-A_*|+\rm{const.}$, which also corresponds to the growth rate of the single unstable direction. Furthermore, we construct the edge state directly as a solution to the stationary equations of motion and compute $\lambda$ from its time evolution, which matches the value obtained from the alternative bisection procedure. We also test the universality of the edge state across different types, shapes and orientations of the perturbation.

The role of the edge state as the mediator between two different superflow solutions can be understood in terms of the winding of the order parameter -- the expectation value of the scalar operator, $\vev$ -- along the periodic superflow direction. The superfluid velocity, $\boldsymbol{u}$, is proportional to $\boldsymbol{\nabla} \arg \vev$, which has quantised values on the periodic box. Thus, once the theory is fixed, the only way to dynamically change $\boldsymbol{u}$ is through the nucleation of defects which unwind $\arg \vev$ as they wrap around the domain: the vortex--antivortex pair. Hence, we name the starting configuration `winding-$n$' background, and the reduced superflow one winding-$(n-1)$. The role of edge states is illustrated in figure \ref{fig:edge_phase_space}.

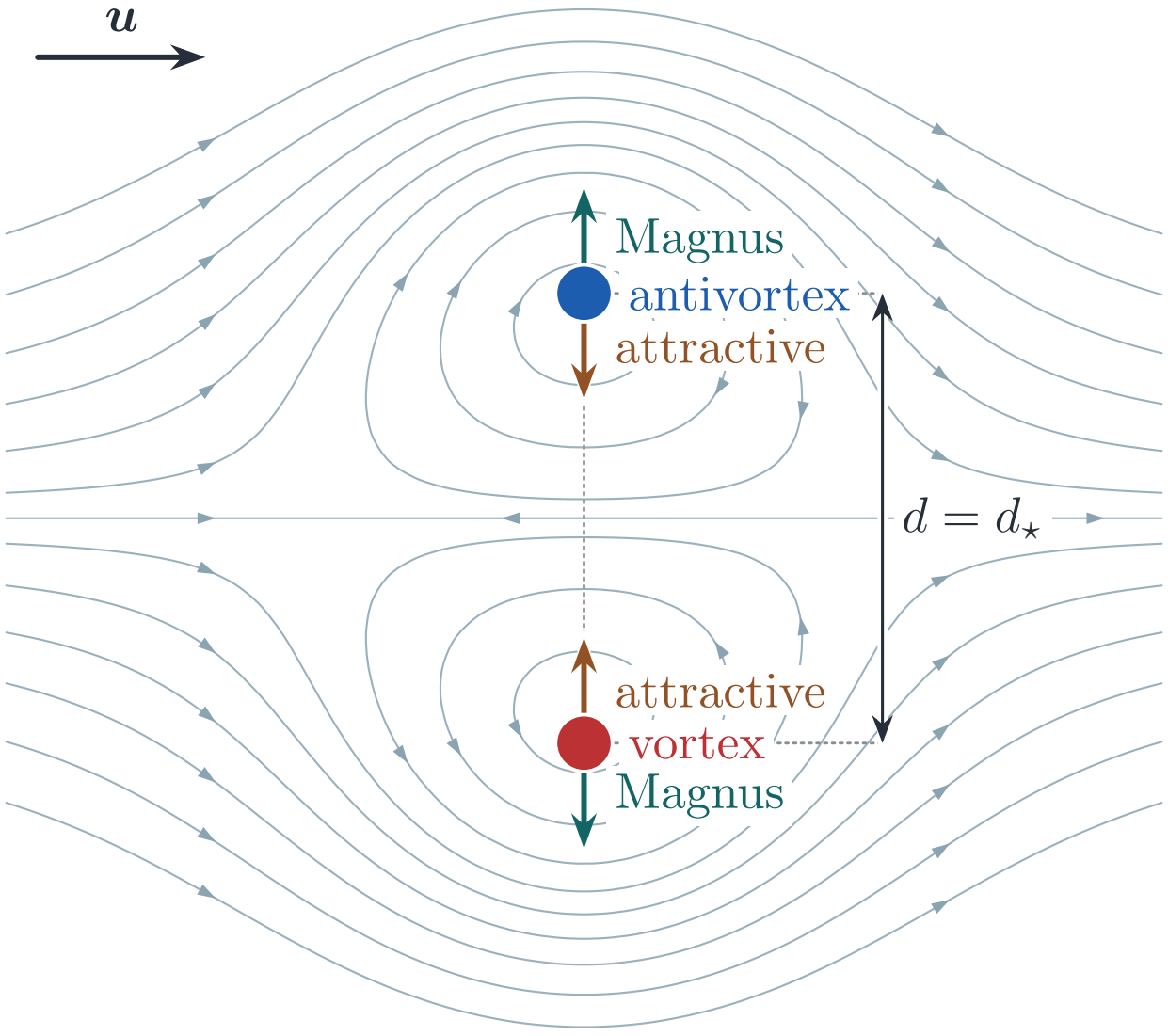
\begin{figure}[t!]
  \centering
    \begin{tikzpicture}[
    x=10.5mm, y=10.5mm, scale=0.85, font=\small, text=diagramink,
    line cap=round, line join=round,
    streamline/.style={draw=flowline!76,line width=.40pt},
    vector/.style={line width=1.13pt,-{Stealth[length=2.45mm,width=1.75mm]},
      preaction={draw=white,line width=2.65pt,-}},
    magnus/.style={vector,draw=magnusgreen},
    attraction/.style={vector,draw=pairbrown},
    induced/.style={vector,draw=velocityviolet,densely dashed},
    labelbg/.style={fill=white,inner sep=1.6pt},
    core/.style={circle,draw=white,line width=.72pt,minimum size=4.0mm,
      inner sep=0pt}
  ]

  \def\coreHeight{1.771}
  \coordinate (antivortex) at (0,\coreHeight);
  \coordinate (vortex) at (0,-\coreHeight);
  \def\forceLength{.83}
  \def\inducedLength{1.32}
  \def\distanceX{2.35}

  \foreach \side in {-1,1}{
    \begin{scope}[yscale=\side]
      \streamprofile{2.939,2.930,2.902,2.855,2.788,2.700,2.588,2.450,2.283,2.081,1.840,1.554,1.234,%
                     .923,.686,.532,.435,.370,.325,.292,.267,.247,.232,.219,.209,.200}
      \streamprofile{3.119,3.111,3.087,3.047,2.989,2.915,2.821,2.709,2.575,2.421,2.244,2.046,1.832,%
                     1.611,1.398,1.210,1.054,.930,.834,.758,.698,.650,.611,.579,.553,.530}
      \streamprofile{3.312,3.305,3.284,3.249,3.199,3.135,3.056,2.962,2.852,2.726,2.586,2.431,2.265,%
                     2.092,1.918,1.751,1.596,1.459,1.341,1.241,1.157,1.087,1.028,.978,.936,.900}
      \streamprofile{3.516,3.510,3.491,3.461,3.418,3.363,3.295,3.215,3.123,3.018,2.902,2.775,2.640,%
                     2.498,2.354,2.210,2.071,1.941,1.821,1.714,1.620,1.537,1.465,1.402,1.347,1.300}
      \streamprofile{3.752,3.747,3.731,3.705,3.668,3.621,3.564,3.496,3.419,3.332,3.235,3.131,3.020,%
                     2.903,2.783,2.661,2.541,2.425,2.314,2.210,2.115,2.028,1.949,1.879,1.816,1.760}
      \streamprofile{4.007,4.002,3.989,3.967,3.935,3.895,3.847,3.789,3.724,3.651,3.570,3.483,3.390,%
                     3.293,3.192,3.089,2.986,2.885,2.786,2.691,2.601,2.516,2.438,2.366,2.300,2.240}
      \draw[streamline] plot[smooth cycle,tension=.55] coordinates {
        (-0.378,0.158) (-0.620,0.174) (-0.861,0.200) (-1.100,0.243) (-1.330,0.318)
        (-1.534,0.448) (-1.667,0.648) (-1.715,0.885) (-1.704,1.126) (-1.653,1.363)
        (-1.571,1.591) (-1.462,1.808) (-1.329,2.010) (-1.172,2.195) (-0.993,2.359)
        (-0.794,2.497) (-0.577,2.605) (-0.346,2.680) (-0.107,2.716) (0.135,2.714)
        (0.374,2.673) (0.603,2.594) (0.818,2.482) (1.015,2.341) (1.191,2.175) (1.346,1.987)
        (1.476,1.783) (1.582,1.565) (1.661,1.336) (1.708,1.098) (1.713,0.856) (1.656,0.622)
        (1.512,0.429) (1.304,0.307) (1.072,0.237) (0.833,0.196) (0.592,0.171) (0.349,0.157)
        (0.107,0.151) (-0.136,0.151)
      };
      \draw[streamline] plot[smooth cycle,tension=.55] coordinates {
        (-0.168,0.564) (-0.407,0.598) (-0.639,0.666) (-0.851,0.781) (-1.020,0.953)
        (-1.114,1.174) (-1.128,1.414) (-1.074,1.650) (-0.969,1.867) (-0.820,2.057)
        (-0.637,2.214) (-0.425,2.330) (-0.194,2.398) (0.047,2.415) (0.286,2.378)
        (0.511,2.290) (0.712,2.157) (0.883,1.986) (1.016,1.785) (1.102,1.559) (1.132,1.320)
        (1.087,1.083) (0.961,0.879) (0.772,0.730) (0.550,0.635) (0.314,0.581) (0.074,0.559)
      };
      \draw[streamline] plot[smooth cycle,tension=.55] coordinates {
        (-0.028,1.049) (-0.227,1.085) (-0.404,1.182) (-0.523,1.343) (-0.551,1.542)
        (-0.485,1.733) (-0.351,1.883) (-0.172,1.976) (0.028,2.002) (0.225,1.957)
        (0.394,1.846) (0.511,1.683) (0.553,1.486) (0.499,1.293) (0.359,1.149) (0.173,1.070)
      };
      \fill[flowline!89] (-2.900,0.440) -- (-3.049,0.425) -- (-3.012,0.340) -- cycle;
      \fill[flowline!89] (2.880,0.449) -- (2.769,0.551) -- (2.731,0.467) -- cycle;
      \fill[flowline!89] (-2.900,1.063) -- (-3.041,1.012) -- (-2.985,0.939) -- cycle;
      \fill[flowline!89] (2.880,1.079) -- (2.797,1.204) -- (2.740,1.132) -- cycle;
      \fill[flowline!89] (-2.900,1.606) -- (-3.040,1.552) -- (-2.982,1.480) -- cycle;
      \fill[flowline!89] (2.880,1.622) -- (2.799,1.748) -- (2.740,1.677) -- cycle;
      \fill[flowline!89] (-2.900,2.080) -- (-3.042,2.032) -- (-2.987,1.958) -- cycle;
      \fill[flowline!89] (2.880,2.095) -- (2.793,2.218) -- (2.738,2.144) -- cycle;
      \fill[flowline!89] (-2.900,2.549) -- (-3.045,2.509) -- (-2.995,2.432) -- cycle;
      \fill[flowline!89] (2.880,2.562) -- (2.786,2.679) -- (2.735,2.602) -- cycle;
      \fill[flowline!89] (-2.900,2.993) -- (-3.047,2.963) -- (-3.002,2.883) -- cycle;
      \fill[flowline!89] (2.880,3.004) -- (2.778,3.115) -- (2.733,3.035) -- cycle;
      \fill[flowline!89] (-1.386,1.930) -- (-1.504,1.837) -- (-1.428,1.785) -- cycle;
      \fill[flowline!89] (1.703,0.776) -- (1.774,0.908) -- (1.683,0.925) -- cycle;
      \fill[flowline!89] (-0.967,1.869) -- (-1.082,1.773) -- (-1.004,1.724) -- cycle;
      \fill[flowline!89] (1.029,0.967) -- (1.145,1.062) -- (1.067,1.112) -- cycle;
      \fill[flowline!89] (-0.488,1.728) -- (-0.600,1.628) -- (-0.520,1.582) -- cycle;
    \end{scope}
  }
  \draw[streamline] (-4.55,0) -- (4.55,0);
  \fill[flowline!89] (-2.900,0.000) -- (-3.043,0.046) -- (-3.043,-0.046) -- cycle;
  \fill[flowline!89] (-0.650,0.000) -- (-0.507,-0.046) -- (-0.507,0.046) -- cycle;
  \fill[flowline!89] (4.100,0.000) -- (3.957,0.046) -- (3.957,-0.046) -- cycle;

  \draw[vector,draw=diagramink] (-4.30,3.63) -- (-2.98,3.63)
    node[above,midway,yshift=1pt] {$\boldsymbol{u}$};
  \draw[diagramink!48,densely dotted,line width=.55pt] (vortex) -- (antivortex);
  \foreach \name/\yy in {antivortex/\coreHeight,vortex/-\coreHeight}
    \draw[diagramink!54,densely dotted,line width=.55pt] (\name) -- (\distanceX,\yy);
  \draw[diagramink,line width=.58pt,Stealth-Stealth,
        preaction={draw=white,line width=2.0pt,-}]
    (\distanceX,-\coreHeight) -- (\distanceX,\coreHeight)
    node[midway,right=2pt,labelbg] {$d=d_{\star}$};

  \foreach \name/\sign/\colour in {antivortex/1/antivortexblue,vortex/-1/vortexred}{
    \draw[magnus] (\name) -- ++(0,{\sign*\forceLength})
      node[midway,right=4pt,labelbg,text=magnusgreen] {Magnus};
    \draw[attraction] (\name) -- ++(0,{-\sign*\forceLength})
      node[midway,right=4pt,labelbg,text=pairbrown] {attractive};
    \node[core,fill=\colour] at (\name) {};
    \node[right=7pt,labelbg,text=\colour] at (\name) {\name};
  }
\end{tikzpicture}
    \caption{Schematic force diagram showing a stationary vortex--antivortex pair in a two-dimensional holographic superfluid at superflow $\boldsymbol{u}$ with a critical separation $d=d_*$ between their cores. For $d>d_*$, the Magnus force due to the current wins over the attractive interaction between the vortices: they 
    separate across the flow, and the system approaches the winding-$(n-1)$ state. On the contrary, when $d<d_*$, attraction is stronger and the pair recombines back to the winding-$n$ configuration.}
    \label{fig:edge_force_diagram}
\end{figure}

Lastly, we identify the physical mechanism that allows for the stationary vortex--antivortex edge state to exist, in terms of a simple force-balance argument as shown in figure \ref{fig:edge_force_diagram}. In particular, the vortex (antivortex) experiences two forces in the direction transverse to the flow: a Magnus force that pushes it downwards (upwards) and the attractive interaction between the pair in the opposite direction. At a critical distance between their cores $d=d_*$, they cancel each other. Along the flow, both feel an opposing velocity induced by their partner. It is precisely at the $d=d_*$ separation when this cancels the background flow, thus achieving a stationary state. The critical distance $d_*$ decreases as the background superflow is increased, and when it is of the order of the vortex size, the pair merges into a `peanut'-shaped vortex-free $\vev$ depletion.

Analogous states in dissipationless superfluids modelled by the Gross–Pitaevskii equation have been constructed before: the so-called Jones-Roberts solitons \cite{CAJones_1982}. These form a continuous family of travelling wave solutions in a condensate at rest interpolating between a vortex--antivortex pair at low propagating speeds, $U$, and a `rarefaction pulse' at higher $U$. The transition between the two happens continuously as the cores merge together when their separation, $d$, is of the order of the vortex size for large enough $U$, similarly to what we find here for the stationary edge states as the background superflow is changed. Thus, in this paper, we construct the holographic realisation of Jones-Roberts solitons in the presence of dissipation. Crucially, Jones-Roberts solitons have been observed recently in Bose-Einstein condensates \cite{PhysRevLett.119.150403} and paraxial quantum fluids of light \cite{PhysRevLett.134.233401}.

The structure of the paper is as follows. In section \ref{sec:setup}, we introduce the holographic model and tools used in the rest of the paper. This includes the finite superflow homogeneous stationary solutions and their phase diagram, as well as the alternative methods to perturb them dynamically. In section \ref{sec:edge}, we present the results obtained via the bisection edge tracking approach, and we construct the edge states directly solving the stationary equations of motion. There, we extract the same critical exponent $\lambda$ from both techniques. We also discuss the existence of the edge state in superflows above Landau's critical velocity and a different class of stationary solutions uniform in the $y$-direction. Finally, we conclude in section \ref{sec:discussion} with a summary and future directions.

\section{Holographic Setup}
\label{sec:setup}
 
\subsection{Equations of motion}
We study the real-time dynamics of a $(2+1)$-dimensional holographic superfluid \cite{Hartnoll:2008vx,Hartnoll:2008kx} in its symmetry-broken phase in the probe limit on a spatial torus $S^1_{L_x}\times S^1_{L_y}$.
The boundary theory is dual to a bulk Abelian-Higgs model,
\begin{equation}
\mathcal{L} = -\frac{1}{4}F_{ab}F^{ab} - |D\Psi|^2 - m^2|\Psi|^2 ,
\qquad D_a = \nabla_a - i A_a ,
\label{eq:AH-lagrangian}
\end{equation}
propagating on a fixed planar AdS$_4$ black brane,
\begin{equation}
ds^2 = \frac{L^2}{z^2}\Big(-f(z)\,dv^2 - 2\,dv\,dz + d\boldsymbol{x}^2\Big),
\qquad
f(z) = 1-\left(\frac{z}{z_h}\right)^{3},
\label{eq:metric}
\end{equation}
written in ingoing Eddington--Finkelstein coordinates, so that infalling boundary conditions at the horizon $z=z_h$ correspond to regularity of the fields there; $z=0$ is the conformal boundary and $\boldsymbol{x}=(x,y)$ are the boundary spatial coordinates with periodic identifications $x\sim x + L_x$ and $y \sim y + L_y$. We work in the probe approximation, so the metric \eqref{eq:metric} is a fixed background and only $\Psi$ and $A_a$ are dynamical. The black brane temperature and temperature of the dual $(2+1)$-dimensional field theory is
\begin{equation}
T = \frac{3}{4\pi z_h}.
\end{equation}

The complex scalar $\Psi$ is dual to a charged scalar operator $\mathcal{O}$ of the boundary theory, and the bulk gauge field $A_a$ is dual to the boundary $U(1)$ current $j^{\mu}$ under which $\mathcal{O}$ is charged. We fix $m^2 L^2 = -2$, which lies in the window admitting two inequivalent quantisations for $\Psi$; we take the quantisation for which $\mathcal{O}$ has dimension $\Delta=2$, i.e.\ we impose a vanishing source for $\Psi$ and read off $\vev$ from the subleading falloff. The equations of motion following from \eqref{eq:AH-lagrangian} are
\begin{equation}
D_a D^a \Psi - m^2 \Psi = 0,
\qquad
\nabla_a F^{ab} = i\big(\overline{\Psi}\,D^b\Psi - \Psi\,\overline{D^b\Psi}\big).
\label{eq:eom}
\end{equation}

In axial gauge $A_z=0$ and writing $\Phi \equiv \Psi/z$, the fields admit the following Taylor series around $z=0$,
\begin{equation}
A_\mu = a_\mu + b_\mu\, z + O(z^2),
\qquad
\Phi = \phi_s + \phi_v\, z + O(z^2).
\end{equation}
From this near boundary behaviour, following \cite{Sonner:2010yx} we can identify the relevant CFT quantities. In particular the $U(1)$ current expectation value is given by
\be
\left<j^\mu\right> = \lim_{z\to 0}\sqrt{-g}F^{z\mu} = b^\mu - \partial_v a^\mu + \partial^\mu a_v,
\label{eq:vev_current}
\ee
where $\rho=\langle j^v\rangle=-b_v$ corresponds to the charge density of the system. With $\Delta=2$ quantisation we set $\phi_s=0$ (no source for $\mathcal{O}$), and then the scalar expectation value is 
\be
\left<\mathcal{O}\right> = \sqrt{2} \phi_v.
\ee
We also introduce the gauge-invariant one-form
\be
\xi_\mu =  \partial_\mu \theta - a_\mu
\label{eq:xi_oneform}
\ee
where $\theta = \arg\left<\mathcal{O}\right>$. In the case of an equilibrium superflow solution, $\xi_i$ gives the superfluid velocity through the relation $u_i = \xi_i/\mu$, where $\mu$ is the chemical potential given by $\mu = a_v$. In what follows it will be convenient to introduce the dimensionless parameter
\be
\zeta = \frac{\xi_x}{T},
\ee
as a measure of a superflow in the $x$-direction that appears in our background state.

Considering the following ansatz for the bulk fields,
\bea
\label{eq:ansatz_IEF}
\Phi&=&\Phi(v, z, x, y)\,,\nn
A&=&A_v(v, z, x, y)dv+A_{x}(v, z, x, y)dx+A_{y}(v, z, x, y)dy\,, 
\eea
where we have fixed axial gauge $A_z=0$, the equations of motion \eqref{eq:eom} read
\begin{eqnarray}
\partial_{vz}\Phi
&=&
\frac{f}{2}\,\partial_z^2\Phi
+\left(\frac{f'}{2}+iA_v\right)\partial_z\Phi
+\frac{1}{2}\left(\partial_x^2+\partial_y^2\right)\Phi
\nonumber\\
&&{}
-iA_x\,\partial_x\Phi
-iA_y\,\partial_y\Phi
-\frac{1}{2}\left(z+A_x^2+A_y^2\right)\Phi
\nonumber\\
&&{}
+\frac{i}{2}\left(
\partial_z A_v-\partial_x A_x-\partial_y A_y
\right)\Phi , \label{eq:eom_v_Phi}
\\[1ex]
%
0
&=&
\partial_z^2 A_v
-i\left(
\overline{\Phi}\,\partial_z\Phi
-\Phi\,\partial_z\overline{\Phi}
\right)
-\partial_x\partial_z A_x
-\partial_y\partial_z A_y , \label{eq:eom_gauss}
\\[1ex]
%
\partial_{vz}A_v
&=&
f\,\partial_z^2 A_v
+\partial_x^2 A_v+\partial_y^2 A_v
-2A_v|\Phi|^2
\nonumber\\
&&{}
-i\left(
\overline{\Phi}\,\partial_v\Phi
-\Phi\,\partial_v\overline{\Phi}
\right)
-\partial_v\partial_x A_x
-\partial_v\partial_y A_y , \label{eq:eom_v_Av}
\\[1ex]
%
\partial_{vz}A_j
&=&
\frac{f}{2}\,\partial_z^2 A_j
+\frac{f'}{2}\,\partial_z A_j
+\frac{1}{2}\sum_{k=x,y}\left(
\partial_k^2 A_j-\partial_j\partial_k A_k
\right)
+\frac{1}{2}\,\partial_j\partial_z A_v
\nonumber\\
&&{}
-A_j|\Phi|^2
-\frac{i}{2}\left(
\overline{\Phi}\,\partial_j\Phi
-\Phi\,\partial_j\overline{\Phi}
\right),
\qquad j\in\{x,y\}.  \label{eq:eom_v_Ai}
\end{eqnarray}
Here, and throughout the rest of the paper, we have set $L=1$ and $z_h=1$ in \eqref{eq:metric} without loss of generality, and, unless otherwise specified, all dimensionful quantities will be given in units of $z_h$. Equations \eqref{eq:eom_v_Phi}, \eqref{eq:eom_v_Av}, \eqref{eq:eom_v_Ai} govern the real-time dynamics of the system, whereas \eqref{eq:eom_gauss} corresponds to the Gauss constraint equation stemming from $U(1)$ charge conservation. 

The equations above form a set of coupled, nonlinear PDEs in $(3+1)$-dimensions which must be solved numerically. We thus discretise the radial $z$ direction into a Chebyshev-Lobatto grid of $N_z$ points spanning $z \in[0, 1]$, and the transverse $x,y$ directions into two periodic Fourier grids $(0,L_x]\times(0,L_y]$ of $N_x$, $N_y$ points. Time evolution is implemented using a standard Runge-Kutta algorithm with timestep $\Delta v$ (see appendix \ref{sec:numerics} for more details). Unless specified otherwise, all the results in this paper are computed using $L_x=L_y=20$, $N_z=30$, $N_x=N_y=150$ and $\Delta v=0.02\,$.

\subsection{Phase diagram for homogeneous solutions}
\label{ssec:PD}
Above a critical charge density $\rho_c$, the trivial solution $\Psi=0$ becomes unstable to scalar condensation, and the system enters the superfluid (broken) phase with $\langle \mathcal{O} \rangle \neq 0$. We consider static, spatially homogeneous background solutions (in axial gauge)
\begin{equation}
\Phi(z) = \phi(z)\, e^{i\varphi(z)}, \qquad A_v = A_v(z), \qquad A_x = A_x(z), \qquad A_y = 0,
\end{equation}
which describe a scalar condensate carrying a uniform superflow along $x$, $u_x>0$; setting $A_x= 0$ recovers the static broken phase with zero superfluid velocity. Substituting into \eqref{eq:eom}, the background equations reduce to the ODE system
\begin{eqnarray}
0
&=&
f^2\phi''+ff'\phi'
+\left[A_v^2-f\left(z+A_x^2+A_y^2\right)\right]\phi , \label{eq:bg1}
\\[1ex]
0
&=&
-fA_v''+2A_v\phi^2 , \label{eq:bg2}
\\[1ex]
0
&=&
\frac{f}{2}A_x''
+\frac{f'}{2}A_x'
-A_x\phi^2 , \label{eq:bg3}
\end{eqnarray}
with primes denoting $\partial_z$, and $\varphi(z)$ is integrated from the constraint equation $f \,\varphi' + A_v=0$, fixing an arbitrary boundary condition at $z=0$ or $z=1$ due to the global $U(1)$ symmetry of the system.

We solve \eqref{eq:bg1}--\eqref{eq:bg3} numerically subject to regularity at the horizon $z=1$ and the boundary conditions $\phi(0)=0$, $A_v'(0)=-\rho$, $A_v(1)=0$, $A_x(0)=-\xi_x$ (the source generating the superflow). For a given $\xi_x$, we find a one-parameter family of solutions labelled by $\rho$. The chemical potential $\mu$ is then read off as $\mu = A_v(0)$. Once we turn on a chemical potential quench as described in section~\ref{ssec:quench}, $A_v(0)$ becomes explicitly time dependent, whereas the total charge density $\rho$ remains exactly conserved throughout the real-time evolution. It is thus natural to label each background by the dimensionless ratio $\rho/T^2$ rather than $\mu/T$, so that a background solution is specified by the pair $(\rho/T^2,\zeta)$. 

In what follows, we choose to fix $\rho/T^2\simeq115.8$ (corresponding to $\rho \,z_h^2=6.6$) and explore the implications of the parameter $\zeta$ on the dynamics of the system. For $\zeta>\zeta_{n}$ the only solution is the normal phase, $\phi=0$. Within the broken phase, $\zeta<\zeta_{n}$, the finite-momentum quasinormal spectrum computed in appendix~\ref{sec:qnm} singles out a second critical velocity, $\zeta_{c}<\zeta_{n}$. At $\zeta_{c}$ the sound speed $c_s^-$ and attenuation $\Gamma^-$ of the counter-propagating sound branch in \eqref{eq:dispersion} vanish simultaneously, signalling the onset of the Landau instability \cite{Herzog:2008he,Gouteraux:2022qix,Arean:2023nnn}. For $\zeta<\zeta_{c}$ all quasinormal mode frequencies, $\omega$, satisfy $\mathrm{Im}\,\omega\leq0$, and the broken phase is a stable (laminar) superflow that persists as the late-time state. For $\zeta_{c}<\zeta<\zeta_{n}$ the counter-propagating sound branch has $\mathrm{Im}\,\omega>0$ for some window of negative momentum, so the background is linearly unstable. The system then relaxes through spontaneously generated phase slips in $\arg \vev$ to a stable configuration at reduced $\zeta < \zeta_c$ \cite{Lan:2020kwn}.

\begin{center}
\begin{tikzpicture}[>=stealth]
\draw[->, thick] (0,0) -- (9,0) node[right] {$\zeta$}; 
\draw[thick] (3,-0.12) -- (3,0.12);
\draw[thick] (6,-0.12) -- (6,0.12);
\node[below=4pt] at (3,0) {$\zeta_{c}\simeq5.504$}; 
\node[below=4pt] at (6,0) {$\zeta_{n}\simeq11.557$}; 
\node[above=7pt, align=center] at (1.5,0) {broken:\\ linearly stable}; 
\node[above=7pt, align=center] at (4.5,0) {broken:\\ linearly unstable}; 
\node[above=7pt, align=center] at (7.5,0) {normal}; 
\end{tikzpicture}
\end{center}

As it can be seen from \eqref{eq:xi_oneform}, there are two terms contributing to $\xi_x$, $\p_x\theta$ and $a_x=A_x|_{z=0}$. On the plane, one can use the residual gauge freedom in $x$ to redistribute the contributions from each term as desired. However, we place the theory on a torus $S^1_{L_x} \times S^1_{L_y}$ which discretises the values that $\p_x\theta$ can acquire to respect periodicity in terms of $L_x$
\be
\p_x \theta = \frac{2\pi n}{L_x}, \qquad n\in \mathbb{Z},
\ee
where $n$ is the winding number of $\vev$ around $S^1_{L_x}$. On the other hand, there are no such restrictions on the constant value of $a_x$, and, without loss of generality, we thus decide to work with background solutions with $\partial_x\theta=0$, $a_x=-\xi_x$ exhibiting a superflow velocity $u_x=\xi_x/\mu$, $u_y=0$. Note that, unless we choose $L_x$ to satisfy $\xi_x L_x=2\pi n$ with $n\in\mathbb{Z}$, one cannot perform a gauge transformation $\p_x\theta=0\to\p_x\tilde{\theta}=\xi_x$, $a_x=-\xi_x\to\tilde{a}_x=0$ and respect periodicity $x \sim x+L_x$ simultaneously. In other words, a background with $a_x=-\xi_x$ and $\p_x\theta=0$ can be interpreted as carrying a `maximum winding number' along $x$ of 
\begin{equation}
n \equiv \floor*{\frac{\xi_x L_x}{2\pi}}.
\end{equation}
In the following, we will refer to this as a \emph{winding-$n$ background}.

\subsection{Perturbations as chemical potential quench}
\label{ssec:quench}
 
We now turn on real-time nonlinear evolution and drive the broken-phase background out of equilibrium with a chemical potential quench. 

Starting from the static background, we perturb the system by promoting the boundary chemical potential to a pulse that is localised in both time and space,\footnote{Note that, during the finite-amplitude quench, the system is driven far from equilibrium, thus $\mu(v,x,y)$ loses its meaning as the thermodynamic chemical potential. We will however abuse nomenclature and name this process `chemical potential quench'.}
\begin{equation}
\mu(v,x,y) = \mu_0\Big[1 - A\,\Lambda(v)\, G(x,y)\Big],
\qquad
\Lambda(v) = \frac{1}{2}\left[\tanh\!\left(\frac{v-v_{\rm on}}{\eta}\right) - \tanh\!\left(\frac{v-v_{\rm off}}{\eta}\right)\right],
\label{eq:quench-profile}
\end{equation}
where $\Lambda(v)$ is a smooth function of unit height, raised over a timescale $\eta$ around $v_{\rm on}$ and lowered back down around $v_{\rm off}$, and $G(x,y)$ is a Gaussian of unit height centred at $(x_0,y_0)$ with width $\sigma$,\footnote{In practice, in order to ensure periodicity is enforced at the edges of the domain, we build the shape as a sum of Gaussian images $G(x,y) = \frac{1}{\mathcal{N}}\sum_{\ell=-M}^M\sum_{s=-M}^M\exp\!\left[-\frac{(x-x_0+\ell L_x)^2+(y-y_0+sL_y)^2}{2\sigma^2}\right]$ normalised to unit height $G(x_0,y_0)=1$. $M$ is chosen such that the omitted images would only contribute at $\sim10^{-18}$, below double precision roundoff error.}
\begin{equation}
G(x,y) = \exp\!\left[-\frac{(x-x_0)^2+(y-y_0)^2}{2\sigma^2}\right];
\label{eq:gaussian_xy}
\end{equation}
$A\geq0$ is the dimensionless quench amplitude that we vary. We fix the peak to be at the centre of the grid $x_0=y_0=10$, the pulse width to $\eta=1$ and the duration to $v_{\rm off}-v_{\rm on}=10$ with $v_{\rm on}=15$ throughout. Because the quench is spatially localised rather than homogeneous, it seeds a broad band of momenta directly; this is what allows a single quench to nucleate a localised vortex--antivortex pair rather than a spatially uniform response.

\subsection{Perturbations as initial data}
\label{ssec:ID}
An alternative to driving the system through its boundary conditions is to perturb the background directly through the initial data, keeping all sources fixed. On the initial slice $v=0$, we take
\bea
\Phi(0,z,x,y) &=& \Phi_{\rm bg}(z)\,\big[1 - S\,G(x,y)\big], \label{eq:ID_profile_Phi}\\
A_x(0,z,x,y) &=& A_{x, \rm bg}(z) \label{eq:ID_profile_Ax}\\
A_y(0,z,x,y) &=& 0 \label{eq:ID_profile_Ay}
\eea
where $G(x,y)$ is the unit-height Gaussian profile \eqref{eq:gaussian_xy}, and $\Phi_{\rm bg}(z)$, $A_{x, \rm bg}(z)$ are the radial solutions of the stationary superflow of section~\ref{ssec:PD}. 

The remaining field, $A_v$, is not free: it is determined on the initial slice by the Gauss constraint \eqref{eq:eom_gauss}, which we integrate in $z$ from the boundary with $A_v(0)=\mu$ and $\partial_zA_v(0)=-\rho$, so that the perturbed configuration carries the same boundary source and total charge as the background. The data \eqref{eq:ID_profile_Phi}--\eqref{eq:ID_profile_Ay} are then evolved with the full nonlinear equations \eqref{eq:eom_v_Phi}, \eqref{eq:eom_v_Av}, \eqref{eq:eom_v_Ai}, and the constraint \eqref{eq:eom_gauss} is monitored throughout the evolution. 

The parameter $S\in[0, 1]$ plays the same role as the quench amplitude: for small $S$ the perturbation disperses back to the winding-$n$ background, while above a threshold $S_*$ it nucleates a vortex--antivortex pair and lowers the winding; we locate $S_*$ by the same bisection procedure as for the quench (section~\ref{sec:edge}).

\section{Edge states}
\label{sec:edge}
In the previous section, we introduced the well-studied holographic model of a $(2+1)$-dimensional superfluid in the probe limit, its homogeneous solutions at finite superflow velocity and two alternative approaches to trigger finite-amplitude perturbations driving its real-time nonlinear dynamics.

In this section, we present a novel inhomogeneous stationary solution of the system that governs dynamical critical phenomena between dissipation back to the winding-$n$ configuration and formation of a propagating vortex--antivortex pair that takes the system to a reduced $\zeta$, winding-$(n-1)$ state. Inspired by analogous results in the study of turbulence within the fluid mechanics literature \cite{Skufca:2006, Schneider:2007,Khapko_2016, Kerswell_nonlinear_nonmodal}, we dub such solutions \emph{edge states} -- states with only one unstable direction at the threshold between two inequivalent superflow configurations.

We track the edge states dynamically by bisecting in the amplitude $A$ of the chemical potential quench, construct them directly by solving the stationary equations of motion, and compute their critical exponent. Bisecting instead in the amplitude $S$ of the initial data perturbation \eqref{eq:ID_profile_Phi} leads to the same edge state and critical exponent, which provides evidence for its universality across different types of perturbation; for definiteness, we present most results for the quench. We show that these edge states are realised as a single stationary vortex--antivortex pair, whose separation between their cores decreases as the background $\zeta$ is increased until the cores merge into a `peanut'-shaped $\vev$ depletion that no longer presents any zeroes. We also comment on their extinction for $\zeta \geq\zeta_c$, as well as other types of stationary solutions with more than one unstable direction.

\subsection{Bisection}
\label{ssec:bisection}
Focusing on the linearly stable superfluid region of the phase diagram $\zeta < \zeta_c$, we perform a Gaussian quench of amplitude $A$ on a background of winding-$n$ as described in section \ref{ssec:quench}. As $A$ is increased, the dynamical response undergoes a sharp qualitative change, revealing critical behaviour between two distinct states. 

For small $A$, the perturbation disperses, i.e. the condensate returns smoothly to the winding-$n$ background with no defect production. For sufficiently large $A$, the quench instead nucleates a drifting vortex--antivortex pair; these subsequently annihilate after wrapping around $y$, and the condensate relaxes into a winding-$(n-1)$ background instead. Tuning $A$ to the threshold separating these two behaviours, $A\approx A_*$, reveals an edge state: a vortex-antivortex bound state or a peanut-shaped region of $|\vev|$ depletion (depending on the value of $\zeta$) is created but it neither disperses immediately nor separates into a propagating vortex--antivortex pair. This structure persists for a time that grows the more finely $A$ is tuned to $A_*$; in terms of phase space, it is a configuration corresponding to a stationary state sitting on the boundary between the winding-$n$ and winding-$(n-1)$ basins, and fine-tuning $A$ allows the system to be held arbitrarily close to it for arbitrarily long. 

In order to track the edge state, we use a simple bisection method. Namely, we start with a dispersive run with $A=A_1<A_*$ and a vortex-producing one with $A=A_2>A_*$, which set the initial bracket $A_* \in(A_1,A_2)$. In run 3, we then fix $A=A_3=(A_1+A_2)/2$ and determine whether it is dispersive or vortex-producing through its time evolution, narrowing the bracket to $A_*\in(A_3,A_2)$ or $A_*\in(A_1,A_3)$ in the former and latter cases, respectively. In total, we perform 38 bisections, i.e. 40 simulations, which result in a final bracket of width $\Delta A\sim 10^{-14}$.

\begin{figure}[t]
    \centering
    \includegraphics[width=1\linewidth]{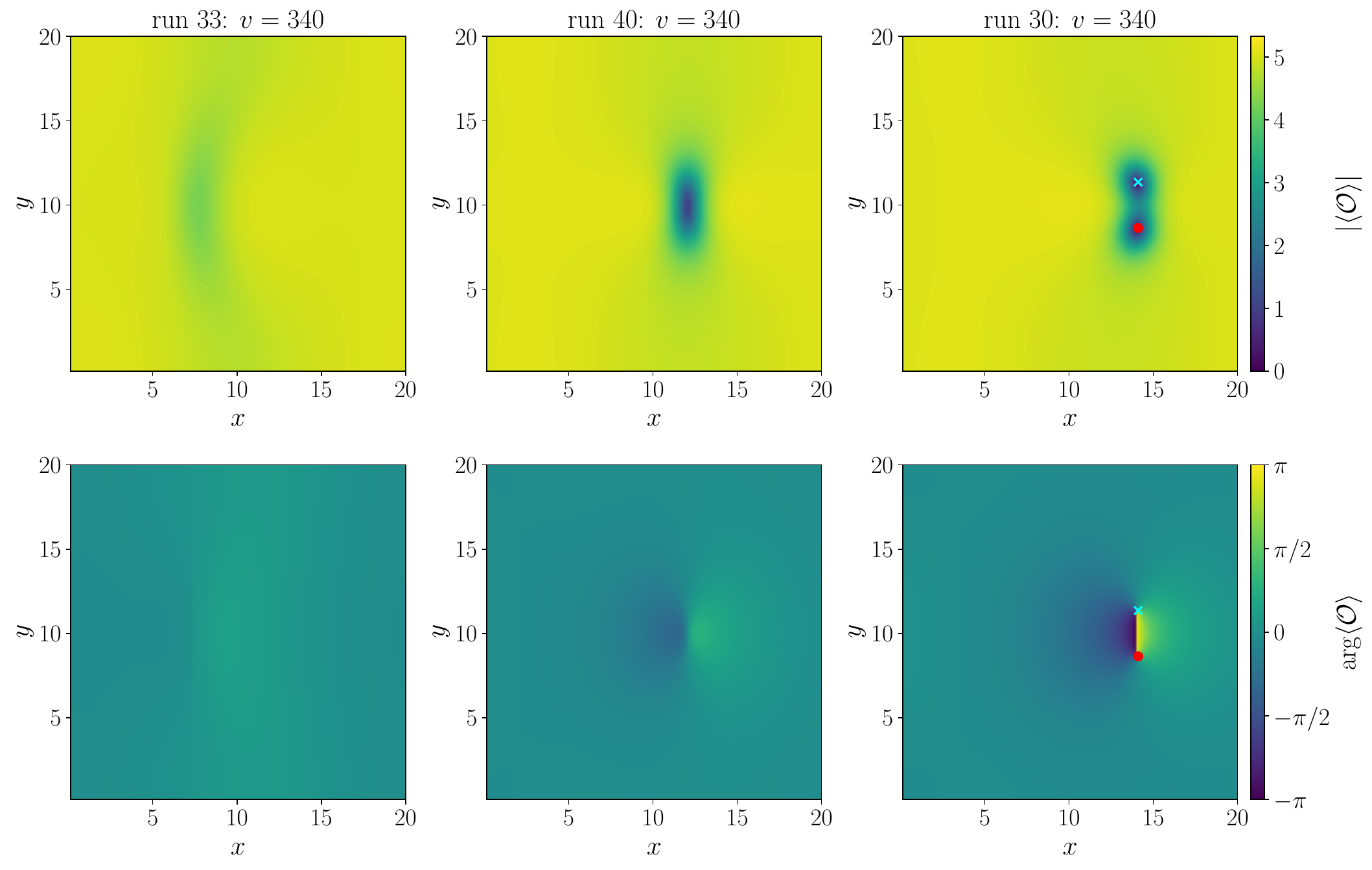}
    \caption{Three different behaviours of a holographic superfluid at finite superflow in response to a localised finite-amplitude perturbation. Density plots display $|\vev|$ (top panel) and $\arg \vev$ (bottom panel) at a fixed time snapshot $v=340$ for three Gaussian quench simulations with $\sigma=1.95/\sqrt{2\log2}$ and different $A$ in \eqref{eq:quench-profile}, resulting from the bisection procedure outlined in section \ref{ssec:bisection}. The unperturbed homogeneous superflow background has $\zeta=4\pi/3\simeq4.19$ and chemical potential $\mu_0 =5.081388618657722$. \textbf{\emph{Left.}} $\mu_0 \,A_{33}=0.9812117132823914$, showing dispersive behaviour where the system relaxes back to the winding-$n$ equilibrium configuration with $\arg \vev=0$. \textbf{\emph{Middle.}} $\mu_0\,A_{40}=0.9812117133205903$, showing a longer lifetime of the near edge state configuration, leaving a smooth imprint on $\arg \vev$. \textbf{\emph{Right.}} $\mu_0\,A_{30}=0.9812117133289576$, showing a vortex (red dot) - antivortex (blue cross) pair drifting along the flow with opposite velocities in $y$, which eventually annihilate due to periodicity. They span a branch cut in $\arg \vev$ with a $2\pi$ discontinuity, which unwinds $\vev$ upon annihilation taking the system to the winding-$(n-1)$ equilibrium configuration.}
    \label{fig:trio}
\end{figure}

Figure \ref{fig:trio} shows snapshots of $|\vev|$ and $\arg \vev$ at the same time for three runs $A_{33}<A_*$, $A_{40}\gtrsim A_*$, $A_{30}>A_*$, illustrating the three different behaviours. On the left, for $A=A_{33}$, the quench is dispersing back to the starting winding-$n$ homogeneous configuration and no defect is created in $\arg \vev$. In the middle, $A=A_{40}$ corresponds to the most fine-tuned quench amplitude where the near edge state configuration (in this case a peanut-shaped depletion without zeros) still persists at that time, leaving a smooth imprint on $\arg \vev$. Finally, on the right, $A=A_{30}$ results in a vortex--antivortex pair being launched along the flow with opposite velocity in $y$. Due to periodic boundary conditions, they eventually encounter each other, annihilate and the system relaxes to the reduced-superflow winding-$(n-1)$ background. The vortex cores correspond to branch points in $\arg \vev$, spanning a branch cut with discontinuity of $2\pi$ between them which unwinds $\vev$ along $x$ once upon annihilation.

In addition to $\vev$, the other natural observable that characterises the response of the superfluid to perturbations is the expectation value of the spatial boundary $U(1)$ current, $\langle \boldsymbol{j} \rangle$, given by \eqref{eq:vev_current}. We record both $\langle j_x\rangle$ and $\langle j_y\rangle$ across the entire domain during all the bisection runs. In particular, we use $\langle j_i\rangle$ to build two scalar quantities that are useful to visualise the critical behaviour when $A\approx A_*$. Namely,

\bea
E^{\langle j\rangle} &\equiv& \frac{1}{2} \frac{1}{L_x L_y}\iint_{S^1_{L_x} \times S^1_{L_y}} dxdy \, \left( \langle j_x \rangle^2 + \langle j_y \rangle^2 \right), \label{eq:E_j}\\
Z^{\langle j\rangle} &\equiv& \frac{1}{L_x L_y}\iint_{S^1_{L_x} \times S^1_{L_y}} dxdy \,\sum_{m,n=x,y} |\p_m \langle j_n\rangle|^2.
\label{eq:Z_j}
\eea
Note that \eqref{eq:E_j} and \eqref{eq:Z_j} have the form of `kinetic energy' and `enstrophy' respectively, but their dimensions do not correspond to those of these quantities, thus we will omit giving them such labels. 

\begin{figure}[t]
    \centering
    \includegraphics[width=0.9\linewidth]{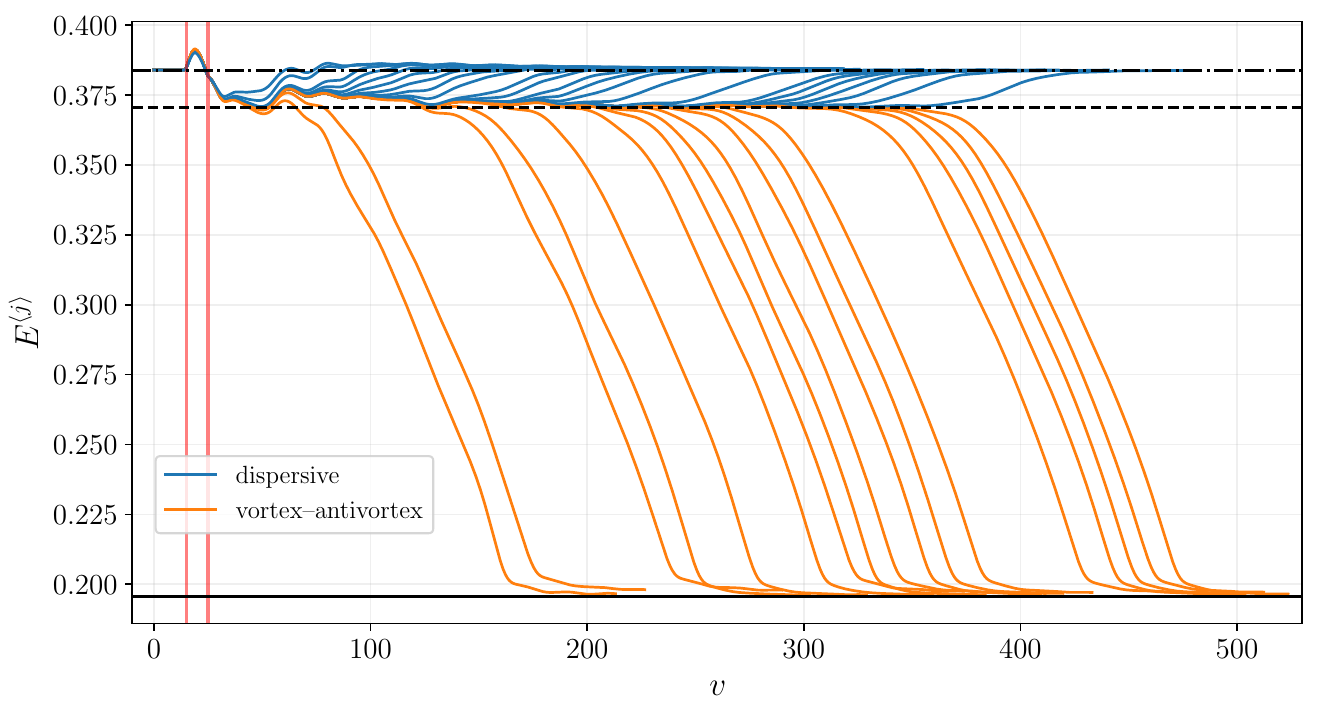}
    \caption{Tracking the edge state of a holographic superfluid at finite superflow dynamically by fine-tuning in the amplitude of the perturbation. Curves show $E^{\langle j \rangle}$ \eqref{eq:E_j} against time for the 40 simulations obtained from the bisection procedure outlined in section \ref{ssec:bisection}. A chemical potential quench of Gaussian shape and amplitude $A$ is turned on at $v_{\rm on}=15$ and off at $v_{\rm off}=25$ (vertical red lines) with $\sigma=1.95/\sqrt{2\log2}$ \eqref{eq:quench-profile}. The dispersive runs with $A<A_*$ (blue solid curves) return to the starting winding-$n$ background value, $E^{\langle j \rangle}\simeq0.384$ (black dot-dash line). Instead, the vortex-producing runs with $A>A_*$ take the system to the winding-$(n-1)$ background, lowering $E^{\langle j \rangle}$ to $E^{\langle j \rangle}\simeq0.196$ (black solid line). An edge curve where blue and orange overlap gets tracked for longer times as $A$ is closer to $A_*$ from both directions. It sits around $E^{\langle j \rangle}\simeq0.370$ (black dash line), which is obtained from the true stationary edge state solution constructed in section \ref{sec:stationary_codim2}. The unperturbed homogeneous superflow background has $\zeta=4\pi/3\simeq4.19$.}
    \label{fig:E_j_time_quench}
\end{figure}

Figure \ref{fig:E_j_time_quench} shows $E^{\langle j\rangle}(v)$ for the 40 quench runs obtained from the bisection procedure, from which the three snapshots of figure~\ref{fig:trio} are taken. During the quench $v_{\rm on} \lesssim v \lesssim v_{\rm off}$, the system is taken out of equilibrium manifested as a small bump in $E^{\langle j\rangle}$ between the red vertical lines. When it is turned off, the superfluid either relaxes back to the winding-$n$ background with $E^{\langle j\rangle} = E^{\langle j\rangle}|_{v=0}$ or a vortex--antivortex pair is produced taking it to the winding-$(n-1)$ equilibrium state with $E^{\langle j\rangle} < E^{\langle j\rangle}|_{v=0}$. As the quench amplitude $A$ gets closer to $A_*$, an edge curve sitting at the overlap between the dispersive and vortex-producing families gets tracked for longer timescales, approaching a specific value of $E^{\langle j\rangle}$. The latter is precisely the one obtained from the stationary solution that we construct in the following subsection.

\begin{figure}[t]
    \centering
    \includegraphics[width=1\linewidth]{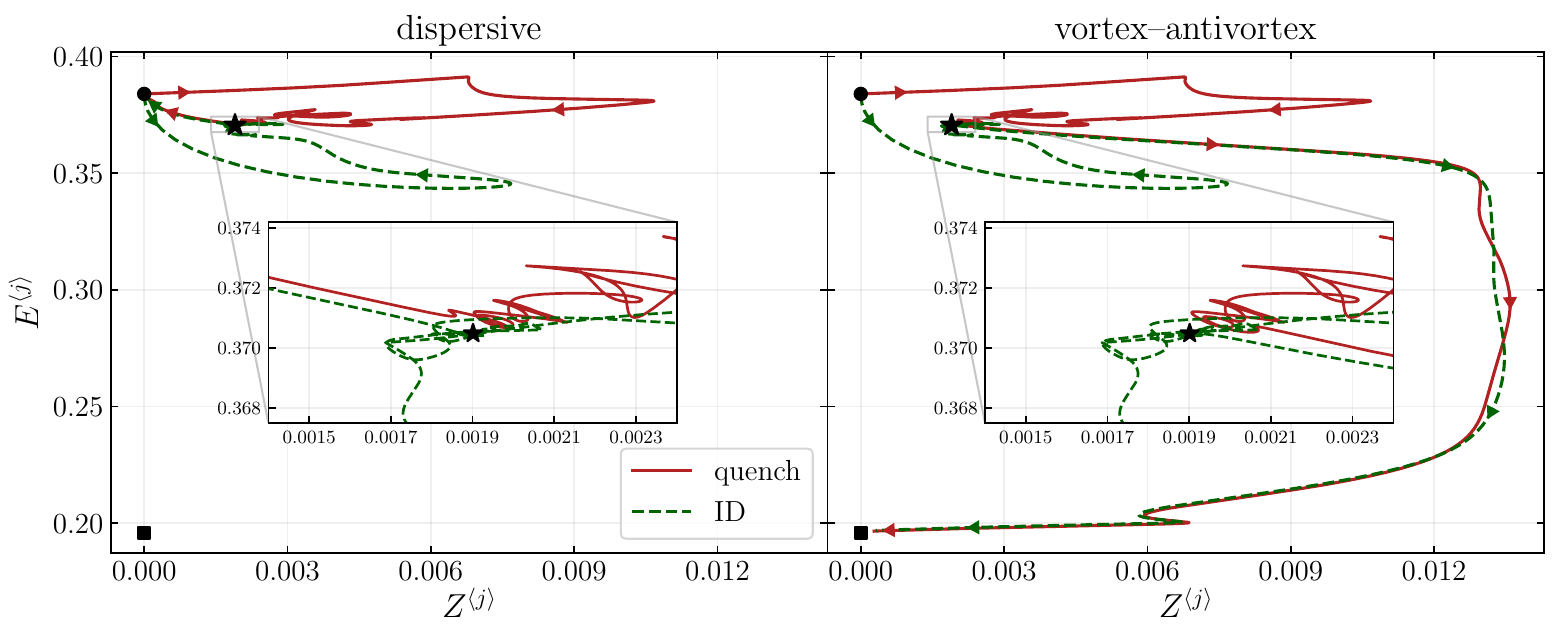}
    \caption{Edge states in a holographic superfluid at finite superflow as universal fixed points for far-from-equilibrium dynamics driven by perturbations with fine-tuned amplitudes. Curves show trajectories of $E^{\langle j\rangle}(v)$ \eqref{eq:E_j} against $Z^{\langle j\rangle}(v)$ \eqref{eq:Z_j} for simulations both undergoing quench perturbations or perturbed directly in their initial data. The solid red curves correspond to quench runs with $\sigma=1.95/\sqrt{2\log2}$ and the dashed green curves denote initial data runs \eqref{eq:ID_profile_Phi}-\eqref{eq:ID_profile_Ay} with $\sigma=2.5/\sqrt{2\log2}$. The unperturbed winding-$n$ background has $\zeta=4\pi/3\simeq4.19$ and chemical potential $\mu_0 =5.081388618657722$. Starting from the winding-$n$ background (black circle), despite following different trajectories, they all approach the same edge state point (black star). After lingering there chaotically for a long time, the dispersive runs return to the winding-$n$ configuration, whereas the vortex-producing ones go to the winding-$(n-1)$ point (black square). \emph{\textbf{Left.}} Dispersive quench run with $\mu_0\,A=0.9812117133202265\lesssim \mu_0\,A_*$ (red solid) and dispersive initial data run with $S= 0.9873618714998882 \lesssim S_*$ (green dash). \emph{\textbf{Right.}} Vortex-producing quench run with $\mu_0\,A=0.9812117133205903\gtrsim \mu_0\,A_*$ (red solid) and vortex-producing initial data run with $S=0.987361871500252\gtrsim S_*$ (green dash).}
    \label{fig:Zj_Ej_trajectories}
\end{figure}

Up until now, we have demonstrated the existence of novel critical dynamics governing vortex formation\footnote{Shortly, we will see that the edge state is realised as a vortex--antivortex bound state when $\zeta$ is low enough. In particular, the distance between their cores decreases as $\zeta$ is increased and, for $\zeta=4\pi/3$ used in this subsection, their cores merge into the peanut-shaped $\vev$ depletion that no longer contains vortices. Thus, when we say `vortex formation' here, we are referring to dynamical propagating vortices.} in a superfluid at finite superflow velocity when it is subjected to perturbations with a fine-tuned amplitude $A$. It is then natural to ask about the universality of the edge state across different types of perturbations. To tackle this point, we show in figure \ref{fig:Zj_Ej_trajectories} the trajectories $(Z^{\langle j \rangle}(v), E^{\langle j \rangle}(v))$ for simulations corresponding to both quench and initial data perturbations. The fine-tuned quench trajectories start from the winding-$n$ background point on this plane, and approach the localised edge state solution in a visually oscillatory manner after the quench is turned off, lingering around it for a timescale that gets larger as $A$ is closer to $A_*$. Following this lingering, the dispersive run with $A\lesssim A_*$ returns to the starting configuration, while the $A\gtrsim A_*$ case produces vortices and relaxes to the winding-$(n-1)$ point when they annihilate. Crucially, the simulations where the perturbation is implemented directly at the level of their initial data (see section \ref{ssec:ID}) visit the same edge state point and exhibit qualitatively similar critical dynamics despite following completely different trajectories. This result is evidence towards the universality of the localised edge state irrespective of the specific features of the perturbation exerted on the superfluid.\footnote{Although not shown in figure \ref{fig:Zj_Ej_trajectories} for clarity of the plot, we have also tested universality against different shapes and orientations of the perturbation, arriving at the same conclusions.}

The lifetime of the intermediate state diverges as $A\to A_*$; we quantify this in section \ref{ssec:critical_exp}.

\subsection{Stationary edge state solution}
\label{sec:stationary_codim2}
\begin{figure}[t]
    \centering
    \includegraphics[width=0.8\linewidth]{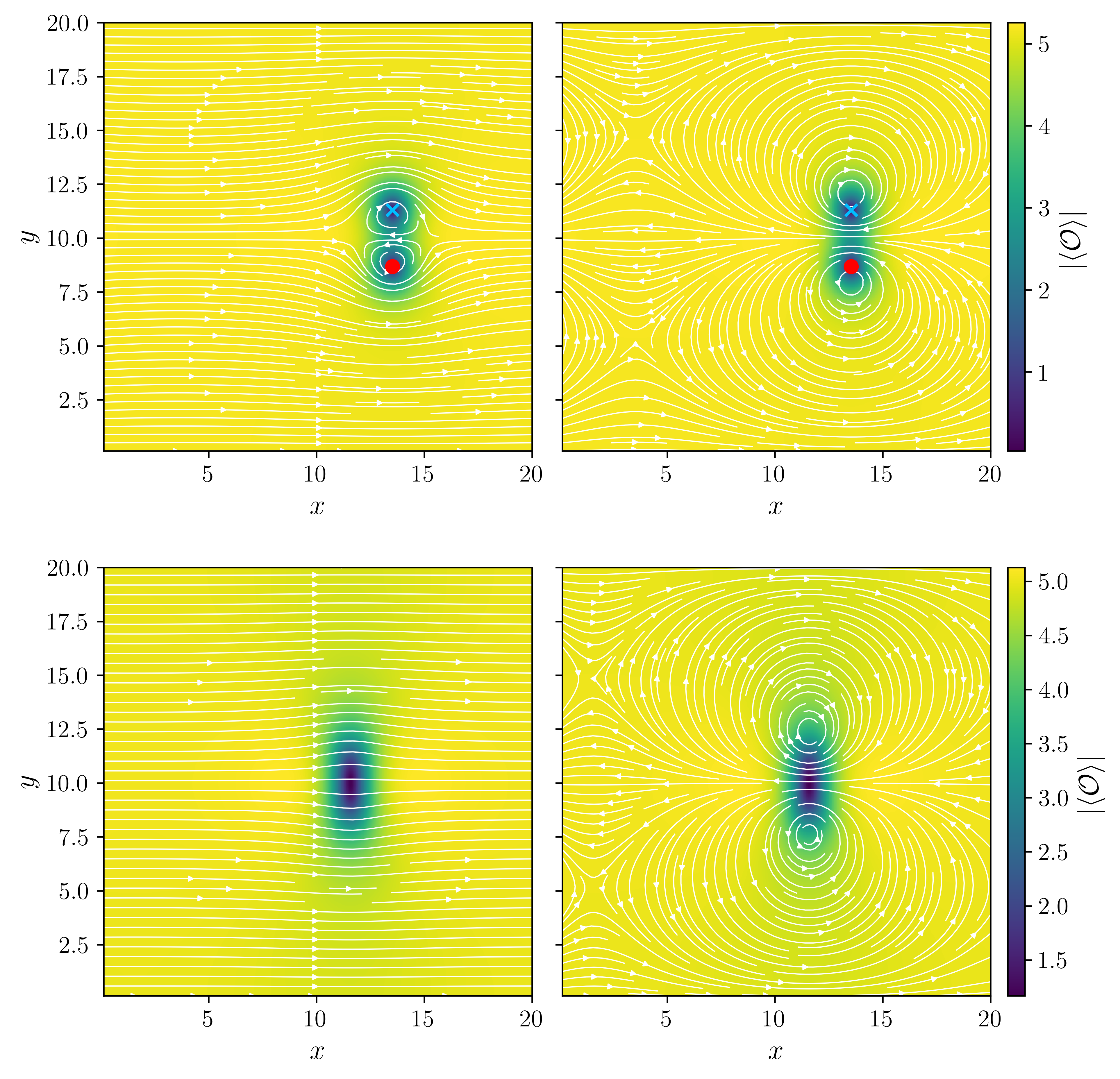}
    \caption{Vortex--antivortex pair and peanut-shaped stationary solutions for a holographic superfluid at finite superflow, representing edge states between two equilibrium homogeneous configurations. The density plots show $|\vev|$ and white arrows on top denote streamlines of the $U(1)$ current $\langle \boldsymbol{j}\rangle$. \emph{\textbf{Top panel.}} The unperturbed homogeneous winding-$n$ background has $\zeta=2\pi/3\simeq2.09$. The edge state consists of a vortex (red dot) -- antivortex (blue cross) pair. \emph{Left}: Streamlines of the total $\langle \boldsymbol{j}\rangle$. \emph{Right}: Streamlines of the incompressible part of $\langle \boldsymbol{j}\rangle$. \emph{\textbf{Bottom panel.}} The unperturbed homogeneous winding-$n$ background has $\zeta=4\pi/3\simeq4.19$. The edge state consists of a peanut-shaped $\vev$ depletion without vortices. \emph{Left}: Streamlines of the total $\langle \boldsymbol{j}\rangle$. \emph{Right}: Streamlines of the incompressible part of $\langle \boldsymbol{j}\rangle$.}
    \label{fig:all_ES}
\end{figure}

The structure of the edge state can be understood from a simple picture of a vortex--antivortex pair held across a uniform superflow $\zeta$. Two effects compete. On the one hand, the Magnus force pushes the two cores apart in the direction transverse to the flow: the vortex whose circulation adds to the background flow on its outer side is pushed outwards, and its partner, of opposite circulation, is pushed outwards on the other side. On the other hand, the energy of the pair grows with the separation $d$ between the cores, so that the pair attracts. Equivalently, each core is advected by the flow of its partner, whose velocity $\sim 1/d$ at the core opposes the background flow. The two effects balance at $d_* \sim 1/(\zeta \,T)$, where the pair is at rest relative to the horizon; this is the edge state (see the diagram in figure \ref{fig:edge_force_diagram} and the solution in the top panel of figure \ref{fig:all_ES}). The balance is unstable in exactly one direction. If $d < d_*$, attraction wins: the cores move back together and annihilate where they were created, and the winding is unchanged. The depletion fills in, and its energy is radiated as sound and absorbed by the horizon. If $d > d_*$, the Magnus force wins: the cores separate across the flow, and because the domain is periodic they eventually meet again from the other side and annihilate. By then the two cores together have swept the whole transverse extent of the torus, and the winding drops from $n$ to $n-1$. The released energy is again radiated as sound. When $d_*$ becomes comparable to the size of a vortex core, the two zeros of $\langle\mathcal O\rangle$ merge and the edge state appears instead as a peanut-shaped depletion without zeros (see the bottom panel of figure~\ref{fig:all_ES}); we return to this below. Note that a vortex--antivortex edge state propels itself perpendicular to the line joining its cores, so it can only be at rest against the superflow when that line is perpendicular to the flow.

The edge state discussed above was constructed directly as a stationary solution of the equations of motion using a Newton--Raphson method, with a snapshot from the bisection as the initial guess. Near the threshold, the bisection runs hover close to the edge state for a long time before departing. We take the full bulk configuration from that hovering stage and use it to start the iteration (see appendix \ref{sec:numerics} for more details).

 The force-balance picture above can be made quantitative without relying on a fluid description of the vortex cores. We use two quantities computed directly from the bulk fields. The first is the energy of the bulk fields on a slice of constant $v$,
\begin{equation}
\varepsilon=-\int d^2x\,dz\,\sqrt{-g}\;T^v{}_v ,
\end{equation}
with $T_{\mu\nu}$ the stress tensor of the gauge and scalar fields, and specifically in axial gauge we have
\begin{equation}
-\sqrt{-g}\,T^v{}_v=\tfrac12 F_{zv}^2+\tfrac12 f\big(F_{zx}^2+F_{zy}^2\big)+\tfrac12F_{xy}^2
+\frac{L^2}{z^2}\Big[f\,|D_z\Psi|^2+|D_x\Psi|^2+|D_y\Psi|^2+\frac{m^2L^2}{z^2}|\Psi|^2\Big],
\end{equation}
Its excess over the uniform superflow, $\Delta\varepsilon=\varepsilon-\varepsilon_{\rm uniform}$, serves as a proxy for the energy of the pair in the force-balance argument above. Since the slice is null, $\varepsilon$ depends only on the fields at one instant, and no time derivatives enter. With the boundary data held fixed, $\varepsilon$ can only decrease, since energy flows into the horizon and the AdS boundary acts as a box. On stationary solutions $\varepsilon$ equals the free energy at fixed charge. Numerically, to compute it we utilise  the numerical solution at each saved time, on the same grid used for the evolution. The integral over $z$ is done with the appropriate Chebyshev quadrature on the same $z$ grid, and the integral over the torus is given by the grid average times the area.

The second quantity of interest is the impulse
\begin{equation}
P = -\int d^2x \,\big(\langle j_x\rangle - j_{\rm bg}\big),
\end{equation}
where $j_{\rm bg}$ is the (uniform) value of $\langle j_x\rangle$ in the initial winding-$n$ superflow. $P$ quantifies the current removed from the box relative to the uniform superflow. Given the way the two vortices spin, their flows add up against the superflow in the region between the cores, and largely cancel outside it. The superflow is therefore reduced mostly in the region between the two cores, and the impulse $P$ is a measure of the size of that region. Unlike $d$, $P$ is defined directly from the boundary current, so it remains well defined when the two zeros merge into a peanut.

\begin{figure}[t]
    \centering
    \includegraphics[width=\linewidth]{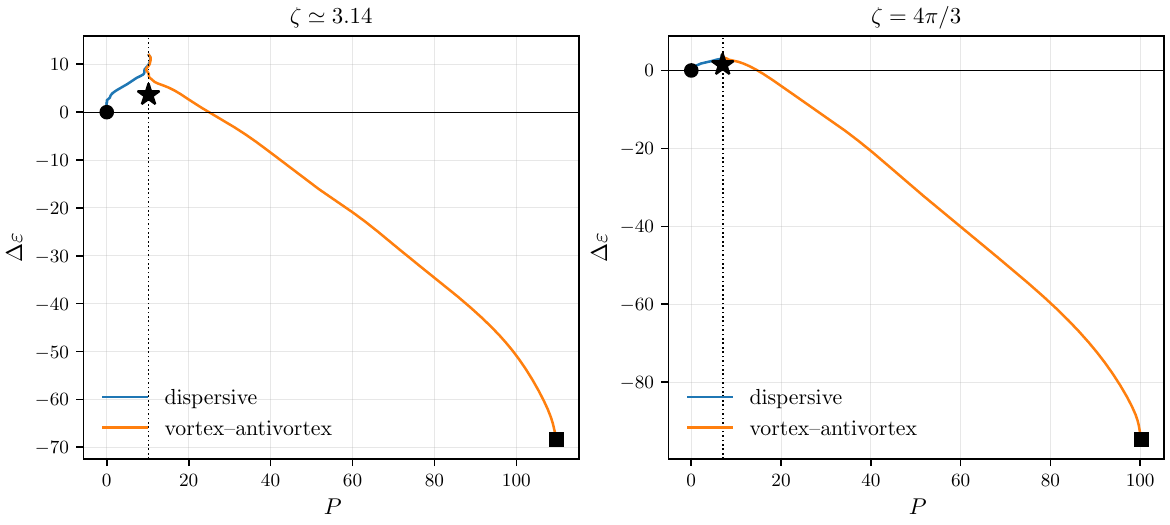}
    \caption{Energy $\Delta \varepsilon$ versus impulse $P$ at late times ($v\ge100$) for the two runs bracketing $A_*$, for a chemical potential quench ($\sigma=1.95/\sqrt{2\ln2}$, $v_{\rm on}=15$, $v_{\rm off}=25$, $\eta=1$) with $\mu_0A_*\simeq1.970$ ($\zeta\simeq3.14$,  $\mu_0\simeq5.029$ left) and $\mu_0\,A_*\simeq0.9812$ ($\zeta=4\pi/3$, $\mu_0\simeq5.081$, right). Blue: dispersive; orange: vortex--antivortex nucleation. The circle marks the initial superflow, the square the superflow with winding $n-1$, and the star the stationary edge state (dotted line at its $P_*$). At $\zeta\simeq3.14$ the edge state contains a vortex--antivortex pair, while at $\zeta=4\pi/3$ it is a peanut-shaped depletion without zeros. Both trajectories turn around at $P\simeq P_*$, but lie above the star because the sound has not yet been fully absorbed by the horizon. The parameters used are: $L_x=L_y=20$, $N_z=20$, $N_x=N_y=160$, $\Delta v=0.05$.}
\label{fig:dE_P}
\end{figure}

Figure~\ref{fig:dE_P} shows $\Delta \varepsilon=\varepsilon-\varepsilon_{\rm uniform}$ against $P$ for runs at the two ends of the final bisection bracket, for $v\ge100$. The curves peak at $P\simeq P_*$, the impulse of the stationary edge state constructed above, and their two ends are the winding-$n$ and winding-$(n-1)$ superflows. They lie  above the edge state itself because the runs still carry some sound that has not yet been absorbed by the horizon. The two panels correspond to $\zeta\simeq3.14$, where the edge state is a vortex--antivortex pair, and $\zeta=4\pi/3\simeq4.19$, where it is a peanut-shaped depletion without zeros, showing that the same energy-barrier picture applies in both cases.

Finally, starting from these solutions, we follow the edge state continuously in $\zeta$. As $\zeta$ increases, the two zeros of $\langle\mathcal O\rangle$ move towards each other and annihilate, but otherwise nothing changes: the Newton--Raphson iteration converges smoothly through this point, and the two counter-rotating eddies of the incompressible flow persist unchanged as shown in the bottom-right plot in figure~\ref{fig:all_ES}. The vortex--antivortex pair and the `peanut' therefore lie on a single branch, and the presence of zeros simply reflects whether $d_*$ is larger or smaller than the core size. Increasing $\zeta$ further, the depletion becomes shallower and more elongated in $y$; in a box of finite $L_y$ it merges with a $y$-independent stripe at $\zeta=\zeta_s<\zeta_c$, which in turn merges with the homogeneous superflow at the Landau threshold $\zeta_c$ (see section~\ref{ssec:codim1}). For $\zeta<\zeta_s$ the stripe still exists but has more than one unstable direction.

 In the absence of dissipation, the edge state has a close relative: the solitary waves that Jones and Roberts constructed in the Gross--Pitaevskii superfluid model, which move at speed $U$ relative to the condensate \cite{CAJones_1982}. They form a single family that runs from widely separated vortex--antivortex pairs at small $U$, through `rarefaction pulses' without zeros, and ends at the speed of sound. Our edge state goes through the same sequence as $\zeta$ increases, and ends at the Landau threshold $\zeta_c$. The difference is dissipation. Without it, each vortex is simply carried along by the flow induced by its partner. A pair with any separation $d$ propagates, more slowly the further apart the two cores are, $U\sim1/d$. No separation is preferred: the potential is flat for this family. The existence of a  horizon changes this. It acts as a normal component at rest, and a vortex that moves relative to it feels friction. Through the Magnus effect, the friction moves the cores transverse to their motion, so $d$ is no longer kept fixed. There is now exactly one separation, $d_*$, at which the induced velocity cancels the superflow and the pair is at rest relative to the horizon. This is the edge state, and it sits at the top of the energy barrier (figure~\ref{fig:dE_P}). A pair with $d<d_*$ moves faster than the superflow, friction pulls the cores together, and they annihilate. A pair with $d>d_*$ moves more slowly, is carried along by the superflow, and friction pushes the cores apart until they wrap around the torus and the winding drops. Jones--Roberts solitons have been observed in Bose--Einstein condensates~\cite{PhysRevLett.119.150403} and in quantum fluids of light \cite{PhysRevLett.134.233401}.

\subsection{Critical exponents}\label{ssec:critical_exp}

A distinctive feature of critical behaviour is the divergence of some physical observables as the critical point is approached. Here, as it is clear from figure \ref{fig:E_j_time_quench}, the lifetime of the intermediate state tracked by the edge curve diverges as $A\to A_*^\pm$. The divergence of the lifetime is controlled by a scaling law, whose critical exponent is governed by the unstable eigenvalue of the edge state itself. In this section we compute the critical exponent associated to the lifetime scaling from the quench bisection of the `peanut' edge state in figure \ref{fig:E_j_time_quench}, and show that it matches the most unstable eigenvalue of the edge state solution.

\begin{figure}[t]
    \centering
    \includegraphics[width=0.8\linewidth]{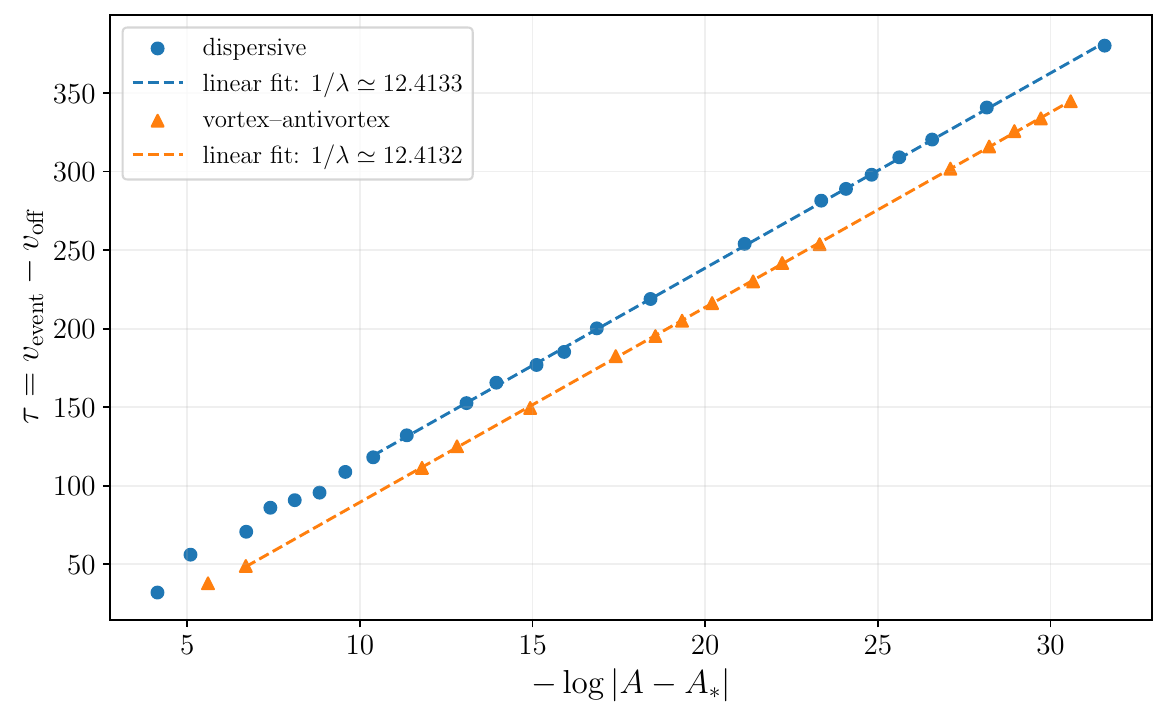}
    \caption{Dynamical critical behaviour of edge states in holographic superfluids at finite superflow demonstrated as the logarithmic divergence of characteristic timescales as criticality is approached from both directions. Points show $\tau_{\rm disp}$ (blue) and $\tau_{\rm vortex}$ (orange) measuring the lifetime of the intermediate near edge state dynamics against $-\log|A-A_*|$ for 40 bisection quench runs. Both diverge logarithmically as $A\to A_*^\pm$, a signature of critical behaviour at $A=A_*$. The last 16 points from each outcome are fitted to $\tau(A)=-\frac{1}{\lambda} \log|A-A_*|+\text{const.}$, both extracting the coefficient $1/\lambda\simeq12.413$ in agreement. For this plot and corresponding fit we use $\mu_0\,A_*=0.9812117133203256$, which lies inside the final bisection bracket of width $\Delta A \sim 10^{-14}$. The starting homogeneous winding-$n$ background has $\zeta=4\pi/3\simeq4.19$ and chemical potential $\mu_0 =5.081388618657722$.}
    \label{fig:critical_lambda_bisection}
\end{figure}

Approaching the edge state from two sides of $A_*$ requires two different lifetime definitions, one for dispersive behaviour, $\tau_\text{disp}(A)$, and one for vortex production, $\tau_\text{vortex}(A)$. In cases where $A< A_*$ we define $\tau_\text{disp}(A)$ as the time elapsed from the quench turn-off at $v_{\rm off}=25$ to $v=v_{\rm event}$, the first instance such that the following condition is satisfied,\footnote{Note that the choice of $0.8$ here is arbitrary, and we expect that other choices will only differ by a systematic shift in $\tau_{\rm disp}(A)$, leading to the same critical exponent. We have not verified this.}
\be
\frac{\min_{x,y}|\vev|}{|\vev_{\rm bg}|} \geq 0.8 \quad \text{for} \;\; v\in[v_{\rm event}, v_{\rm event}+5].
\ee
That is, when $|\vev|$ has recovered everywhere to at least 80\% of the initial uniform background value, and stays that way for 5 consecutive time units. In cases when $A>A_*$, we define $\tau_{\rm vortex}(A)$ as the timescale between $v_{\rm off}$ and $v_{\rm event}=v_{\rm first-pair}$, time at which the produced vortex pair is first detected.\footnote{Recall that for the superflow value $\zeta=4\pi/3$ in figure \ref{fig:E_j_time_quench}, the edge state does not contain vortices as seen in the bottom panel of figure \ref{fig:all_ES}. For lower values of $\zeta$ where the edge state is a vortex--antivortex pair (top panel of figure \ref{fig:all_ES}), the definition of $\tau_{\rm vortex}(A)$ should be modified appropriately.} The results are shown in figure \ref{fig:critical_lambda_bisection}, which demonstrates that both lifetimes diverge logarithmically as
\be
\tau(A) = -\frac{1}{\lambda} \log|A - A_*| + \text{const.} ,
\ee
where a fit gives $1/\lambda\simeq 12.4$ in units of $z_h = 1$, consistently for both lifetimes. Although not shown here for brevity, we have also verified $1/\lambda \simeq 12.4$ from an independent initial data bisection campaign as outlined in section \ref{ssec:ID}. We note that this is the result for $\zeta = 4\pi/3$, we observe that $\lambda$ decreases as we increase $\zeta$.

Next we verify that the same critical exponent emerges from the linear spectrum of perturbations to the edge state itself. Instead of performing a linear analysis of a cohomogeneity-3 stationary solution, we perform a full time evolution using our existing time evolution code in the linear regime. We begin with a stationary edge state solution constructed directly, as in section \ref{sec:stationary_codim2}, and use it as initial data in the time evolution code. We can either perturb it slightly to trigger the most unstable eigenvalue, or wait for a while after which numerical errors will seed the instability. The solution then begins to depart linearly from the stationary solution according to the most unstable eigenvalue,
\begin{equation}
    \Phi(v, z, x, y) = \Phi_\text{stationary}(z,x,y) + \delta \Phi(z,x,y) e^{\lambda_d v}.
\end{equation}
We measure $\lambda_d$ by fitting to the dynamics, and find the value $1/\lambda_d \simeq 12.4$, in good agreement with the critical exponent confirmed above. 

Finally, we note that the linear spectrum for the edge state also includes damped QNMs. These can be seen by observing that for values of $A$ sufficiently close to $A_*$ in the quench experiment of figure \ref{fig:E_j_time_quench}, the energy oscillates as its deviation from the edge state decays. This is consistent with the act of tuning $A$ projecting out the unstable direction and exciting only the remaining stable modes. 

In this section we have focused on the parameters of figure~\ref{fig:E_j_time_quench}, $\zeta=4\pi/3$ and $\rho/T^2\simeq115.8$. We have repeated the analysis for a few other values of $\zeta$ and found the same behaviour: the lifetime diverges logarithmically as $A\to A_*^\pm$, and the exponent extracted from the bisection agrees with the growth rate of the unstable mode of the corresponding stationary edge state. We have not, however, studied systematically how $\lambda$ and the profile of the edge state depend on the box size $L_x$, $L_y$. Since the flow around the edge state decays only as a power law, some finite-size effects are to be expected, and a study in larger boxes would be needed to obtain values in the infinite-volume limit.

\subsection{Beyond the Landau threshold}
\label{ssec:unstable}

The edge state does not survive beyond the Landau threshold: it merges with the homogeneous superflow at $\zeta_c$. 

For $\zeta>\zeta_c$, where the background superflow is linearly unstable, a Gaussian quench eventually reduces the winding. For $\zeta$ slightly above the critical value, the way this happens still bears an imprint of the edge state. For large $A$, a vortex–antivortex pair is nucleated from a localised depletion right after the quench, and the winding drops on the same short timescale as in the stable region. For small $A$, the perturbation first relaxes, and the winding only drops once the $y$-independent unstable mode of the background has grown into a stripe, which then breaks up into a vortex–antivortex pair; the time this takes increases as $A$ decreases. The linear growth rate of the background mode increases quickly as we go deeper into the unstable region, and by $\zeta\simeq7.12$–$7.54$ its inverse is comparable to $1/\lambda$ at $\zeta=4 \pi/3$, so the two routes can no longer be distinguished by their timescales.

\begin{figure}[t]
    \centering
    \includegraphics[width=\linewidth]{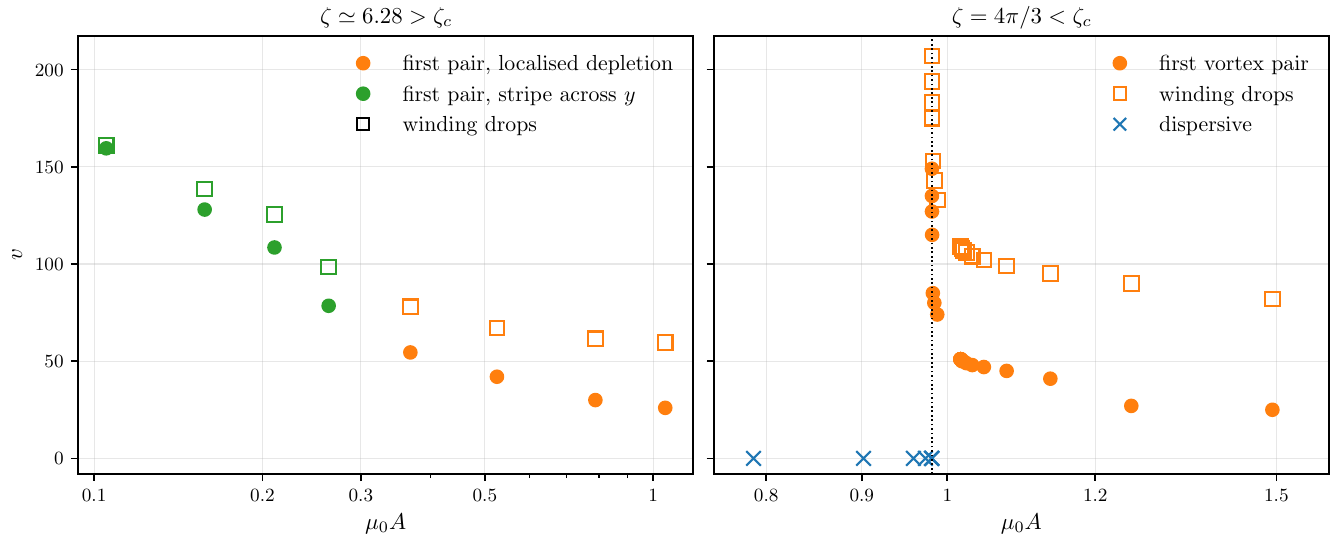}
    \caption{Time of the first vortex--antivortex pair (filled circles) and of the drop in winding (open squares) versus $\mu_0A$, for the quench of eq.~\eqref{eq:quench-profile}. \emph{\textbf{Left.}} $\zeta\simeq6.28>\zeta_c$, $\mu_0\simeq5.255$; every amplitude nucleates a pair and the nucleation time grows as $A\to0$. \emph{\textbf{Right.} }$\zeta=4\pi/3<\zeta_c$, $\mu_0\simeq 5.081$; crosses are dispersive runs, and the dotted line marks $\mu_0A_*\simeq0.9812$, near which the time spent close to the edge state grows. The parameters used are: $L_x=L_y=20$, $N_z=20$, $N_x=N_y=160$, $\Delta v=0.05$.}
    \label{fig:unstable_region}
\end{figure}

Above $\zeta_c$ the two routes are not separated by a threshold in $A$, so there is no state near which the evolution can linger, even for a finite time. This is clearest in the time at which the first vortex–antivortex pair appears, plotted against $A$ in figure~\ref{fig:unstable_region}.  In the stable region, no vortices are created for $A<A_*$, while as $A\to A_*^+$ both the vortex-creation time and the time until the winding drops diverge as $-\lambda^{-1}\log|A-A_*|$, reflecting the time spent near the edge state (section~\ref{ssec:critical_exp}). In the unstable region, vortices are eventually created for every $A$, because the background is unstable, and the time this takes grows as $A$ decreases without diverging at any finite amplitude. The first-pair time can (in principle) change by a finite step where the pair nucleates from a different structure (a localised depletion at larger $A$, or a stripe across $y$ at smaller $A$), but the time at which the winding drops varies continuously, and there is no amplitude near which the evolution lingers.

\subsection{Stripe edge states}
\label{ssec:codim1}

\begin{figure}[t]
    \centering
    \includegraphics[width=0.6\linewidth]{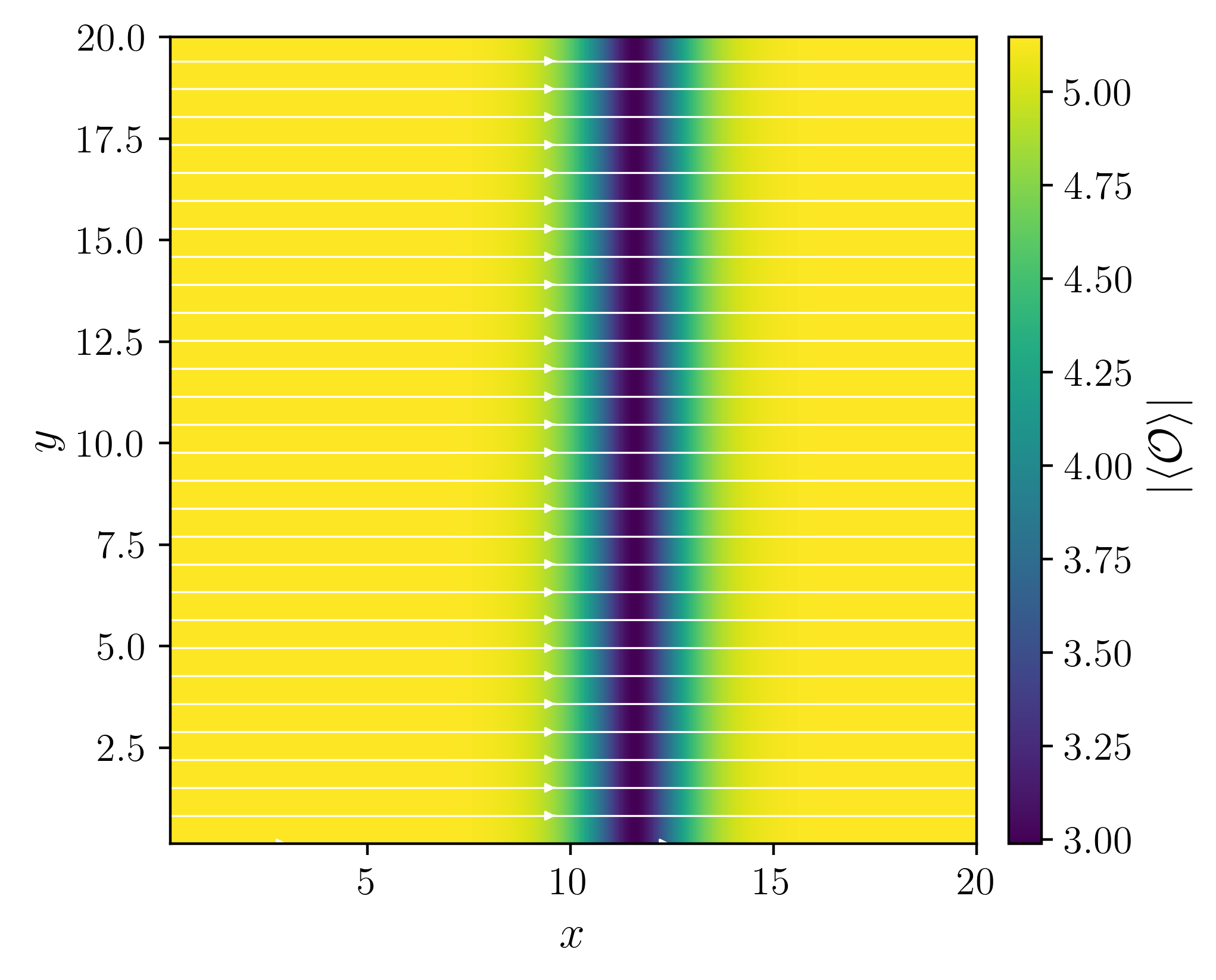}
    \caption{Stationary solution for a holographic superfluid at finite superflow, representing a critical configuration between two equilibrium homogeneous states with more than one unstable direction, hence not strictly an edge state. The density plot shows a uniform in $y$ region of depleted, but not vanishing, $|\vev|$. On top, white arrows show the streamlines of the $U(1)$ current $\langle \boldsymbol{j}\rangle$. The starting homogeneous winding-$n$ background has $\zeta=4\pi/3\simeq4.19$.}
    \label{fig:codim1_notES}
\end{figure}

Besides the localised edge state, the system admits a $y$-independent stationary solution: a stripe of depleted $|\vev|$ localised in $x$;  see figure~\ref{fig:codim1_notES}. In the range of $\zeta<\zeta_{c}$ we have explored, it separates the same two homogeneous equilibrium states, but it is only an edge state for $\zeta_{s}\le \zeta<\zeta_{c}$. For  $\zeta<\zeta_{s}$ it is not an edge state because it has more than one unstable direction: in addition to the mode that disperses it or reduces the winding, it is unstable to modulations along $y$ (snake modes), and a small kick makes it break up into a vortex--antivortex pair.  For example, at $\zeta\simeq4.19$ and $L_y=12$  the $y$-independent unstable mode grows at $\lambda\simeq0.07$, while the snake modes with one and two wavelengths along $y$ grow at $\lambda\simeq0.09$ and $0.06$; the fastest instability is therefore not the same one as in the previously constructed edge states. Consistently, bisecting the amplitude of a $y$-independent quench does not produce a lingering state whose lifetime diverges at threshold.

At $\zeta=\zeta_{s}$ the localised edge state of section~\ref{sec:stationary_codim2}, which grows increasingly elongated in $y$ as $\zeta$ increases, merges with the stripe once its extent matches $L_y$. For $\zeta_{s}\le \zeta<\zeta_{c}$ the stripe is therefore the only edge state, and it has a single unstable direction. As $\zeta$ approaches $\zeta_{c}$ the stripe becomes increasingly shallow, until it merges with the homogeneous background at $\zeta=\zeta_{c}$.

Unlike the localised edge state, the stripe is not a finite perturbation of the background: it extends across the whole box in $y$, so its energy grows with $L_y$. The range $\zeta_{s}\le \zeta < \zeta_{c}$ in which it is the edge state is therefore a finite-size effect, and in an infinitely long box ($L_y\to\infty$) the stripe cannot be reached by any localised finite-energy perturbation. Note that as $L_y$ increases, $\zeta_{s}\to \zeta_{c}^-$, indicating that the range of $\zeta$ where the stripe  is in fact an edge state (one single unstable direction) is purely an effect of the finite box size. 

\section{Discussion}
\label{sec:discussion}
In this paper we studied how a holographic superfluid at finite superflow responds to localised perturbations of finite amplitude, in the region where the homogeneous superflow is linearly stable. We considered one-parameter families of perturbations, either a Gaussian quench of the chemical potential or a Gaussian deformation of the initial data. Below a critical amplitude the perturbation disperses and the system returns to the winding-$n$ superflow. Above it, a propagating vortex--antivortex pair forms, the vortices annihilate due to periodicity, and the system settles to the winding-$(n-1)$ superflow. Tuning the amplitude to the threshold, the evolution approaches an intermediate state and stays close to it for a time that grows as $-\lambda^{-1}\log|A-A_*|$. Borrowing the term from studies of the transition to turbulence in shear flows \cite{Skufca:2006,Schneider:2007,Khapko_2016}, we call this state an edge state.

We also constructed the edge state directly, as a stationary solution of the equations of motion, using a Newton--Raphson method seeded by a snapshot from the bisection. Perturbing the solution along its unstable direction, it either disperses or lowers the winding, depending on the sign of the perturbation. The growth rate of this instability agrees with the exponent $\lambda$ measured from the lifetimes, $1/\lambda\simeq12.4$ for the parameters of figure~\ref{fig:critical_lambda_bisection}, on both sides of the threshold. This is what one expects from a stationary state with a single unstable direction. The quench and initial data families approach the same state, which suggests that the edge state, and with it the exponent, does not depend on the details of the perturbation. We have only checked this for the families described here, together with a few other shapes and orientations of the Gaussian, and our findings suggest it holds more generally.

We expect that these results could be phrased in the language of nonlinear optimal perturbations (NLOPs) \cite{Kerswell_2014,Kerswell_nonlinear_nonmodal}, which are fixed by an initial energy $\varepsilon_{\rm init}$ and a target time $\tau_*$. In our system the energy $\varepsilon$ in the total energy norm can only decrease or stay constant, since energy is carried into the horizon by sound and the AdS boundary acts as a box. Let $\varepsilon_{\rm edge}$ denote the energy of the edge state, i.e.\ corresponding to the star in figure~\ref{fig:dE_P}, and take the NLOP to maximise $\varepsilon(\tau_*)$. Although we have not explicitly computed NLOPs, we anticipate the following picture. For $\varepsilon_{\rm init}>\varepsilon_{\rm edge}$ and large $\tau_*$, the NLOP is a specific initial profile that radiates exactly $\varepsilon_{\rm init}-\varepsilon_{\rm edge}$ as sound and is reshaped by the evolution into the edge state. For $\varepsilon_{\rm init}=\varepsilon_{\rm edge}$ there is no energy to spare: any reshaping would radiate, so the NLOP is the edge state itself, up to translations and a global phase. For $\varepsilon_{\rm init}<\varepsilon_{\rm edge}$ the barrier cannot be crossed, and a perturbation of the winding-$n$ superflow always returns to it. In the total energy norm, the minimal seed, namely the perturbation of smallest initial size that does not return to the winding-$n$ superflow, is therefore the edge state itself. Note that an NLOP defined by maximising the (total) energy never leads to the winding-$(n-1)$ superflow: that state has the lowest energy, so the optimisation always prefers the edge state.  The situation is different in shear flows, where the NLOP is defined using the kinetic energy of the perturbation alone. That energy is not monotonic, since it can grow transiently by drawing on the mean flow; only the total energy is  \cite{Carballo:2025ryd}. The analogue here is the energy carried by the scalar perturbation $\Psi-\Psi_{\rm bg}$, which can grow by drawing on the gauge field and remains large once the winding has dropped. It would be interesting to test this picture constructing NLOPs directly, as this would provide a systematic method for finding edge states and critical phenomena in other systems.

Our results are closely analogous to critical phenomena in gravitational collapse \cite{Choptuik:1993jv,Gundlach:2007gc}. There, a one-parameter family of initial data (labeled by $p$) is tuned to the threshold between dispersal and black hole formation. Near the threshold, the evolution approaches a critical solution with a single unstable mode, and this solution does not depend on the family of initial data. Two types of behaviour are known. In type II the critical solution is self-similar, and black holes of arbitrarily small mass can form \cite{Choptuik:1993jv}. In type I the critical solution is stationary, the time spent near it scales as $-\lambda^{-1}\log|p-p_*|$, and the black holes that form have a finite minimum mass \cite{Choptuik:1996yg}. Our edge state plays the role of a type I critical solution: it is stationary, it has a single unstable mode, the lifetimes scale logarithmically, and the two end states differ by a finite amount: one unit of winding. One difference is that in gravitational collapse the energy is carried away to infinity, while in our case it is absorbed by the horizon.

There are several direct extensions of this work. We have worked at a single charge density, $\rho/T^2\simeq115.8$, where the transition from the superfluid to the normal phase at large superflow is continuous. At other values of $\rho/T^2$ this transition can become first order \cite{Herzog:2008he}, and the homogeneous superflow can coexist with other branches of solutions. It would be interesting to see how the edge state branch connects to these, and whether it still merges with the uniform flow at the Landau threshold. Changing $\rho/T^2$ also shifts the critical velocities $\zeta_c$ and $\zeta_n$, and changes how strongly the condensate is damped by the horizon. It would be useful to map out the dependence of the critical exponent on both $\zeta$ and $\rho/T^2$. A further extension is to higher winding. One can start from a background with larger winding, or consider larger perturbations, where the winding drops by more than one unit and several pairs form at once. It would be interesting to know whether there are analogous edge states with more than one pair, and how they are related to the one studied here. Furthermore, all our results are in the probe limit. In this limit the black brane is fixed: it acts as a heat bath and absorbs the momentum and energy released when the winding drops. Including the backreaction would allow the background temperature and the normal component to fluctuate dynamically. Preliminary simulations including backreaction, performed with code developed with the assistance of generative AI tools and not yet independently verified in detail, indicate that the edge state persists, but we have not studied its structure or the exponent $\lambda$ in detail.

Multiple broader questions remain open. A natural one is whether the edge state is specific to holography. Its non-dissipative counterpart, the Jones--Roberts soliton, is a solution of the Gross--Pitaevskii equation \cite{CAJones_1982}, and at finite temperature it is known to decay slowly into the thermal cloud \cite{Krause:2024tua}. Our results indicate that a superflow relative to the thermal component stops this decay at a particular separation, at which the soliton becomes a saddle with a single unstable direction. This could be tested in dissipative Gross--Pitaevskii or Ginzburg--Landau models, as well as in superfluid hydrodynamics. When the cores are well separated, a description in terms of point vortices with mutual friction may suffice to determine $d_*$ and $\lambda$, in which case the microscopic theory would enter only through a small number of transport coefficients. It also remains to be understood to what extent edge states govern more complex dynamics, such as strong quenches or turbulent flows in which many vortex pairs are created and annihilated.

Jones--Roberts solitons have been observed experimentally in Bose--Einstein condensates \cite{PhysRevLett.119.150403} and in paraxial quantum fluids of light \cite{PhysRevLett.134.233401}, where they remain long-lived despite the presence of dissipation. In the latter, the soliton evolves continuously from a vortex dipole into a rarefaction pulse as it propagates through the inhomogeneous background, in close analogy with the behaviour of our edge state as $\zeta$ is varied. In both experiments, however, the soliton propagates through a condensate at rest. Observing an edge state would instead require a condensate flowing relative to the thermal component, with the soliton held stationary. Such flows are available in ring-shaped condensates carrying a persistent current \cite{Moulder:2012} and in condensates moving past an obstacle \cite{Neely_Samson}, and in both cases the strength of the perturbation can be controlled. Close to threshold, one would expect a long-lived localised depletion that eventually either fills in or separates into a vortex--antivortex pair, with a lifetime scaling as $-\log|A-A_*|$. Thermal and quantum fluctuations, weaker damping and trap inhomogeneities will obscure this behaviour very close to $A_*$, but since the lifetime grows only logarithmically, the scaling should be accessible at moderate distances from the threshold.

\section*{Acknowledgements}
It is a pleasure to thank Blaise Goutéraux and Michal Heller for discussions.
J.C. is supported by the Royal Society Research Grant RF/ERE/210267. 
C.P. is supported by a Royal Society -- Research Ireland University Research Fellowship via grant URF/R1/211027. 
B.W. is supported by a Royal Society University Research Fellowship and in part by the Science and Technology Facilities Council (Consolidated Grant ``New Frontiers In Particle Physics, Cosmology And Gravity''). We acknowledge the use of generative AI tools for assistance with part of the coding and plotting of the results presented in this paper.

\appendix
\section{Quasinormal Modes of the Broken Phase}
\label{sec:qnm}
We now linearise around a broken-phase background $\{\phi(z),\varphi(z),A_v(z),A_x(z), A_y(z)\}$. Writing the background scalar in real and imaginary parts, $\Phi = \phi\,e^{i\varphi} \equiv \Phi_r + i\Phi_i$, we perturb every bulk field,
\begin{equation}
\Phi \to \Phi + \delta\Phi, \qquad A_a \to A_a + \delta A_a ,
\end{equation}
and decompose the perturbations into plane waves along the translationally invariant boundary directions,
\begin{equation}
\delta X(v,z,\boldsymbol{x}) = \delta X(z)\, e^{-i\omega v + i k_x x + i k_y y},
\label{eq:pw-ansatz}
\end{equation}
for $\delta X \in \{\delta\Phi_r,\delta\Phi_i,\delta A_v,\delta A_x,\delta A_y\}$. Note that we still work with axial gauge, hence $A_z=\delta A_z=0$.

Substituting \eqref{eq:pw-ansatz} into the linearisation of \eqref{eq:eom} gives a coupled system of six ODEs in $z$,
\begin{eqnarray}
0 &=&
f\delta\Phi_r''
+(f'+2i\omega)\delta\Phi_r'
-\left(k_x^2+k_y^2+z+A_x^2+A_y^2\right)\delta\Phi_r
\nonumber\\
&&{}
-2A_v\delta\Phi_i'
+\left[2i(k_xA_x+k_yA_y)-A_v'\right]\delta\Phi_i
-2\Phi_i'\delta A_v-\Phi_i\delta A_v'
\nonumber\\
&&{}
-2\Phi_r\left(A_x\delta A_x+A_y\delta A_y\right)
+i\Phi_i\left(k_x\delta A_x+k_y\delta A_y\right),
\label{eq:lin_Phir}\\[1ex]
0 &=&
-f\delta\Phi_i''
-(f'+2i\omega)\delta\Phi_i'
+\left(k_x^2+k_y^2+z+A_x^2+A_y^2\right)\delta\Phi_i
\nonumber\\
&&{}
-2A_v\delta\Phi_r'
+\left[2i(k_xA_x+k_yA_y)-A_v'\right]\delta\Phi_r
-2\Phi_r'\delta A_v-\Phi_r\delta A_v'
\nonumber\\
&&{}
+2\Phi_i\left(A_x\delta A_x+A_y\delta A_y\right)
+i\Phi_r\left(k_x\delta A_x+k_y\delta A_y\right),
\label{eq:lin_Phii}\\[1ex]
0 &=&
-\delta A_v''
+ik_x\delta A_x'
+ik_y\delta A_y'
\nonumber\\
&&{}
+2\Phi_r'\delta\Phi_i
-2\Phi_i'\delta\Phi_r
+2\Phi_i\delta\Phi_r'
-2\Phi_r\delta\Phi_i',
\label{eq:lin_Av}\\[1ex]
0 &=&
-\left(k_x^2+k_y^2+2\Phi_r^2+2\Phi_i^2\right)\delta A_v
-\omega\left(k_x\delta A_x+k_y\delta A_y\right)
+i\omega\delta A_v'
\nonumber\\
&&{}
+2f\left[
\Phi_r'\delta\Phi_i-\Phi_i'\delta\Phi_r
+\Phi_i\delta\Phi_r'-\Phi_r\delta\Phi_i'
\right]
\nonumber\\
&&{}
+if\left[k_x\delta A_x'+k_y\delta A_y'\right]
+2i\omega\left(\Phi_i\delta\Phi_r-\Phi_r\delta\Phi_i\right)
-4A_v\left(\Phi_r\delta\Phi_r+\Phi_i\delta\Phi_i\right),
\label{eq:lin_Az}\\[1ex]
0 &=&
f\delta A_x''
+(f'+2i\omega)\delta A_x'
-\left(k_y^2+2\Phi_r^2+2\Phi_i^2\right)\delta A_x
+k_xk_y\delta A_y
\nonumber\\
&&{}
-4A_x\left(\Phi_r\delta\Phi_r+\Phi_i\delta\Phi_i\right)
+2ik_x\left(\Phi_r\delta\Phi_i-\Phi_i\delta\Phi_r\right)
+ik_x\delta A_v',
\label{eq:lin_Ax}\\[1ex]
0 &=&
f\delta A_y''
+(f'+2i\omega)\delta A_y'
-\left(k_x^2+2\Phi_r^2+2\Phi_i^2\right)\delta A_y
+k_xk_y\delta A_x
\nonumber\\
&&{}
-4A_y\left(\Phi_r\delta\Phi_r+\Phi_i\delta\Phi_i\right)
+2ik_y\left(\Phi_r\delta\Phi_i-\Phi_i\delta\Phi_r\right)
+ik_y\delta A_v'.  \label{eq:lin_Ay}
\end{eqnarray}

We are interested in the case where there is no background superflow in the $y$ direction, implying $A_y=0$. Moreover, for the purpose of identifying the linear stability of the background, it is enough to consider perturbations with momentum only in $x$, $k_y=0$, such that \eqref{eq:lin_Ay} decouples and we can set $\delta A_y=0$ consistently. The 5 remaining equations are related through the Bianchi identity $\nabla_b \nabla_a F^{ab}=0$, but this does not automatically guarantee that the constraint equation \eqref{eq:lin_Az} is satisfied for a solution of the other 4 -- we still need to enforce it when solving the system.

Because the metric \eqref{eq:metric} is already written in ingoing coordinates, no additional infalling factor need be extracted by hand: regularity of $\delta X(z)$ at $z=z_h=1$ is the correct horizon boundary condition for a quasinormal mode, and together with normalisable (source-free) fall-off at $z=0$, $\delta X|_{z=0}=0$, it defines a well-posed eigenvalue problem for $\omega$ at fixed $k_x$. Note that the residual gauge transformations
\bea
\delta\Phi &=& i \Phi \Lambda, \label{eq:lin_puregauge_Phi}\\
\delta A_a &=& \p_a \Lambda, \label{eq:lin_puregauge_A}
\eea
could in principle contaminate the spectrum of quasinormal modes with unphysical pure gauge solutions of the form $\Lambda=\lambda(z)e^{-i\omega v+ik_x x}$. However, having set axial gauge $\delta A_z=0$ implies $\lambda'(z)=0$ through \eqref{eq:lin_puregauge_A} with $a=z$. This, combined with the source-free boundary conditions at $z=0$, $\delta A_v|_{z=0} = \delta A_x|_{z=0}=0$, results in $\lambda=0$, removing the ambiguity.

Equations \eqref{eq:lin_Phir}--\eqref{eq:lin_Av}, \eqref{eq:lin_Ax} are linear in $\omega$, so discretising $\partial_z$ on the Chebyshev grid turns the boundary value problem into a generalised eigenvalue problem $\mathcal{M}_0\, \boldsymbol{\delta X} = \omega\, \mathcal{M}_1\, \boldsymbol{\delta X}$, where $\boldsymbol{\delta X}$ now denotes the length $4 N_z$ vector containing the discretised fields. We use the rows corresponding to the $z=0$ values of the fields to impose $\delta X|_{z=0}=0$, and replace the $\delta A_v|_{z=1}$ row by equation \eqref{eq:lin_Az} evaluated there. The solutions $\{\boldsymbol{\delta X}_n, \omega_n(k_x)\}$ are the quasinormal modes and their respective frequencies of the broken phase background at fixed momentum in $x$.

At $\zeta=0$ (no superflow) the background is isotropic and the spectrum depends on $k=|k_x|$ alone. The lowest lying mode is the sound mode, with dispersion
\begin{equation}
\label{eq:dispersion}
\omega(k) = c_s\, k - i\,\Gamma\, k^2 + O(k^3)
\end{equation}
at small $k$, where $c_s$ is the sound speed and $\Gamma$ its diffusive attenuation, both fixed by $\rho/T^2$. Turning on a background superflow ($\zeta>0$) breaks the isotropy of the dispersion relation: $c_s$ and $\Gamma$ split into the parallel and anti-parallel branches, $c_s^+(\zeta), \Gamma^+(\zeta)$ and $c_s^-(\zeta), \Gamma^-(\zeta)$ respectively. As $\zeta$ is increased, the attenuation of the antiparallel branch, $\Gamma^-$, decreases correspondingly, and at $\zeta=\zeta_{c}$ we find $c_s^-=0$ and $\Gamma^-=0$ simultaneously: beyond this point $\mathrm{Im}\,\omega(k)>0$ for a band of small $k$ on the antiparallel branch, i.e. the mode grows rather than decay. This is precisely the Landau instability threshold: for $\zeta>\zeta_{c}$ the laminar broken phase background is linearly unstable to long wavelength counter-propagating sound perturbations \cite{Herzog:2008he,Gouteraux:2022qix,Arean:2023nnn}.

\section{Details on the numerical implementation}
\label{sec:numerics}
We use numerical methods to solve for the homogeneous superflow backgrounds in section \ref{ssec:PD}, to compute the spectrum of QNMs around such backgrounds as described in appendix \ref{sec:qnm}, to perform the 3+1 time evolutions of the holographic superfluid governed by equations \eqref{eq:eom}, and to find the inhomogeneous stationary edge state solutions of section \ref{sec:edge}. 

In all of the problems above, we use spectral methods, discretising the radial holographic direction $z$ into a Chebyshev-Lobatto collocation grid of $N_z$ points spanning from the AdS boundary at $z=0$ to the event horizon at $z=1$, and the boundary spatial directions $x,y$ into periodic Fourier grids $(0, L_x]\times(0,L_y]$ of $N_x,\,N_y$ points. Derivatives with respect to $z$ are computed in real space using the appropriate Chebyshev differentiation matrices, while derivatives in $x,y$ are taken in Fourier space using FFT methods. Unless otherwise stated, all the results presented in this paper were computed on a grid with $N_z=30,\,N_x=N_y=150$.

The homogeneous superflow backgrounds described by the system of ODEs \eqref{eq:bg1}--\eqref{eq:bg3} are solved using a Newton-Raphson relaxation algorithm, and we use Mathematica's $\verb|Eigensystem|$ function for their corresponding QNM spectra as outlined in appendix \ref{sec:qnm}.

\begin{figure}[h]
    \centering
    \includegraphics[width=0.6\linewidth]{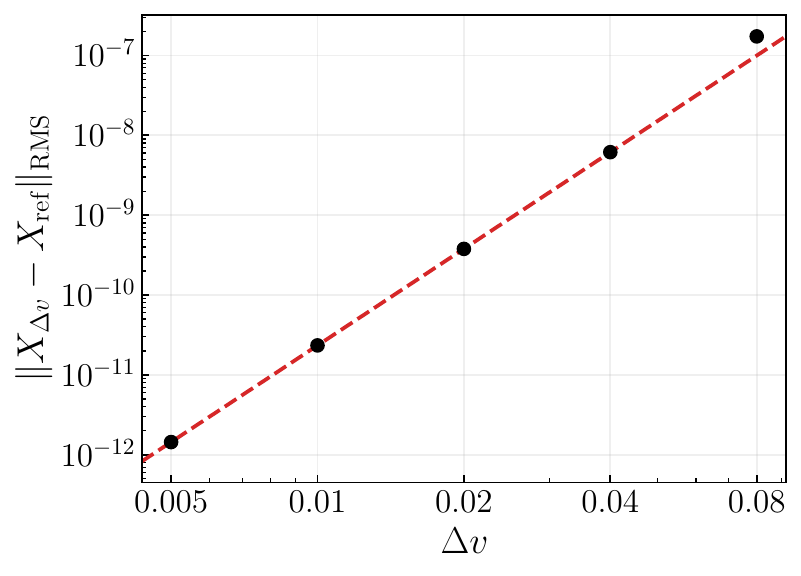}
    \caption{Absolute RMS error for the bulk field configuration measured at $v=0.8$ of the time evolution of Gaussian initial data \eqref{eq:ID_profile_Phi}-\eqref{eq:ID_profile_Ay} with $\sigma=2.5/\sqrt{2\log2}$, $S=0.5$ against the timestep size $\Delta v$ used in the RK4 method. The background superflow parameters are $\rho/T^2\simeq 115.8$ and $\zeta\simeq4.19$. Here $X$ denotes the collection of all 5 real fields, $X=\{\mathfrak{Re}\,\Phi, \mathfrak{Im}\,\Phi, A_v, A_x, A_y\}$, and $\|\cdot\|_{\rm RMS}$ is computed with equal weighting between the fields and in $x,y$, and the appropriate Chebyshev quadrature weights in $z$. The reference value $X_{\rm ref}$ is taken at $\Delta v=5\times10^{-4}$. The red-dash line corresponds to the linear fit excluding the $\Delta v=0.08$ point, with a slope of $\simeq 4.02$ indicating 4\textsuperscript{th} order convergence in $\Delta v$.}
    \label{fig:rk4_convergence}
\end{figure}

Regarding the real-time simulations, after discretising the spatial coordinates in equations \eqref{eq:eom_v_Phi}--\eqref{eq:eom_v_Ai}, a standard 4\textsuperscript{th} order Runge-Kutta (RK4) algorithm is implemented to evolve them in time with $\Delta v$ timestep as follows. Given initial data on the $v=0$ slice for $\mathfrak{Re}\,\Phi$, $\mathfrak{Im}\,\Phi$, $A_x$, $A_y$, the remaining field $A_v$ is determined on that same slice via the Gauss constraint \eqref{eq:eom_gauss}, imposing $A_v|_{z=0}=\mu$, $\p_zA_v|_{z=0}=-\rho$. Alternatively, we can set the initial data to be the one of the homogeneous superflow solutions described in section \ref{ssec:PD} for all fields at once -- this is the approach we take for the simulations undergoing a quench perturbation. To determine their evolution into $v=\Delta v$, first we compute $\p_v \,\mathfrak{Re}\,\Phi$, $\p_v \,\mathfrak{Im}\,\Phi$, $\p_v A_x$, $\p_vA_y$ integrating equations \eqref{eq:eom_v_Phi}, \eqref{eq:eom_v_Ai} in $z$ while keeping the sources at $z=0$ fixed. These are then plugged into equation \eqref{eq:eom_v_Av} to determine $\p_v A_v$, either keeping the initial boundary source fixed or implementing \eqref{eq:quench-profile} when the quench is turned off or on, respectively. This gives us a closed update rule for the 5 real fields that feeds into RK4. To suppress aliasing induced from the nonlinearity of the PDEs, we also apply the $2/3$ rule to all the fields after each timestep is taken, which projects out all Fourier modes with $|m_x|>\floor{N_x/3}$ and/or $|m_y|>\floor{N_y/3}$. On top of that, we monitor the maximum violation of the remaining constraint equation $\mathcal{C}\equiv\,$\eqref{eq:eom_gauss} as a benchmark for the quality of the solution. Unless otherwise stated, for all the simulations shown in this work, we use $\Delta v=0.02$ and $\max |\mathcal{C}|<10^{-5}$ for all times $v\geq0$.\footnote{Note that $\max |\mathcal{C}|$ is particularly sensitive to the resolution in $x,y$, and one can reduce it further increasing $N_x, N_y$ at the cost of more computation time and possibly having to reduce $\Delta v$ to avoid the CFL instability.} Figure \ref{fig:rk4_convergence} shows a convergence test of the error of the bulk fields with respect to a reference value against the timestep $\Delta v$, indicating $\mathcal{O}(\Delta v^4)$ convergence as expected from RK4.

Finally, we also use Newton-Raphson to solve for the inhomogeneous stationary edge state solutions described in section \ref{sec:edge}. In particular, we solve for the 4 real independent fields $Y=\{\mathfrak{Re}\,\Phi, \mathfrak{Im}\,\Phi, A_x, A_y\}$ on the $3$D grid satisfying the stationary version of equations \eqref{eq:eom_v_Phi}, \eqref{eq:eom_v_Ai} with $\partial_v \Phi=0$, $\p_vA_j=0$. To start the process, we take the initial seed to be a snapshot of the bulk configuration from one of the fine-tuned bisection runs when it is hovering close to the edge state. At each Newton iteration, the linear response induced from the remaining field, $\delta A_v$, is determined in terms of $Y$ and $\delta Y$, from the linearisation of the Gauss constraint \eqref{eq:eom_gauss}, and the full $A_v$ is reconstructed from \eqref{eq:eom_gauss} after updating $Y$, keeping the total mean charge fixed to the background value, $\rho$, but allowing it to redistribute locally in $x,y$. In order to have a well-posed linear Newton problem, we add 3 pinning conditions for the symmetry directions of the Jacobian, corresponding to translations in $x$, translations in $y$, and global phase shifts of $\Phi$, using the seed as the reference state. 

\begin{figure}[t]
    \centering
    \includegraphics[width=\linewidth]{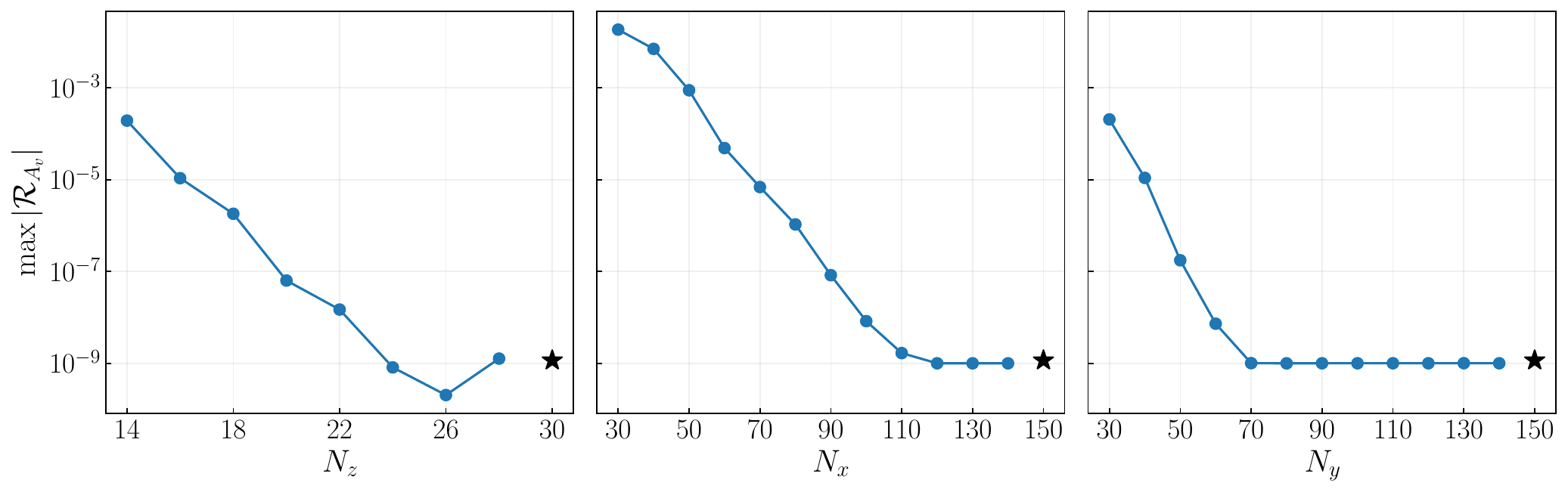}
    \caption{Maximum violation of $\mathcal{R}_{A_v}=0$ over the 3D grid for the stationary edge state solution of the bottom panel of figure \ref{fig:all_ES} against the number of points used in each direction, while keeping the remaining ones fixed to $N_z=30$, $N_x=150$, $N_y=150$. The star denotes the result for the resolution used in the main text. For each point, Newton is stopped when the relative correction step falls below or equal to $10^{-9}$. The initial decrease before the plateau in each direction is consistent with the exponential convergence expected from the spectral methods used: Chebyshev in $z$ and Fourier in $x,y$.}
    \label{fig:grid_Newton_convergence}
\end{figure}

We use SciPy's GMRES iterative linear solver with left-preconditioning. The latter consists of an independent radial linear system per transverse Fourier mode, constructed from averaging $Y$ over $x,y$ at each Newton iteration, and removing the terms corresponding to scalar-gauge couplings and the $\delta A_v$ feedback. The stationary solutions presented in the main text were verified to satisfy all the stationary equations of motion -- including the unused equation $\mathcal{R}_{A_v}\equiv f\,\partial_z^2 A_v
+\partial_x^2 A_v+\partial_y^2 A_v
-2A_v|\Phi|^2$ from \eqref{eq:eom_v_Av} -- up to $2\cdot 10^{-9}$ in their residuals. In particular, figure \ref{fig:grid_Newton_convergence} displays the maximum value of $|\mathcal{R}_{A_v}|$ against the number of grid points in each direction as a benchmark to test the accuracy of the solutions, showing evidence for the exponential convergence expected from spectral methods. 

\newpage

\bibliographystyle{ytphys}
\bibliography{refs}

\providecommand{\href}[2]{#2}\begingroup\raggedright\begin{thebibliography}{10}

\bibitem{Trefethen1993}
L.~N. Trefethen, A.~E. Trefethen, S.~C. Reddy, and T.~A. Driscoll, ``Hydrodynamic stability without eigenvalues,'' \href{http://dx.doi.org/10.1126/science.261.5121.578}{{\em Science} {\bfseries 261} no.~5121, (1993) 578--584}.

\bibitem{Orszag1971AccurateSO}
S.~A. Orszag, ``{Accurate solution of the Orr–Sommerfeld stability equation},'' \href{https://api.semanticscholar.org/CorpusID:6076327}{{\em Journal of Fluid Mechanics} {\bfseries 50} (1971) 689 -- 703}.

\bibitem{Reddy93}
S.~C. Reddy, P.~J. Schmid, and D.~S. Henningson, ``{Pseudospectra of the Orr-Sommerfeld Operator},'' \href{http://www.jstor.org/stable/2102271}{{\em SIAM Journal on Applied Mathematics} {\bfseries 53} no.~1, (1993) 15--47}.

\bibitem{Gustavsson_1991}
L.~H. Gustavsson, ``{Energy growth of three-dimensional disturbances in plane Poiseuille flow},'' \href{http://dx.doi.org/10.1017/S002211209100174X}{{\em Journal of Fluid Mechanics} {\bfseries 224} (1991) 241–260}.

\bibitem{Henningson_Lundbladh_Johansson_1993}
D.~S. Henningson, A.~Lundbladh, and A.~V. Johansson, ``A mechanism for bypass transition from localized disturbances in wall-bounded shear flows,'' \href{http://dx.doi.org/10.1017/S0022112093001429}{{\em Journal of Fluid Mechanics} {\bfseries 250} (1993) 169–207}.

\bibitem{ButlerFarrell}
K.~M. Butler and B.~F. Farrell, ``{Three‐dimensional optimal perturbations in viscous shear flow},'' \href{https://doi.org/10.1063/1.858386}{{\em Physics of Fluids A: Fluid Dynamics} {\bfseries 4} no.~8, (08, 1992) 1637--1650}.

\bibitem{Reddy_Henningson_1993}
S.~C. Reddy and D.~S. Henningson, ``Energy growth in viscous channel flows,'' \href{http://dx.doi.org/10.1017/S0022112093003738}{{\em Journal of Fluid Mechanics} {\bfseries 252} (1993) 209–238}.

\bibitem{Hartnoll:2008vx}
S.~A. Hartnoll, C.~P. Herzog, and G.~T. Horowitz, ``{Building a Holographic Superconductor},'' \href{http://dx.doi.org/10.1103/PhysRevLett.101.031601}{{\em Phys. Rev. Lett.} {\bfseries 101} (2008) 031601}, \href{http://arxiv.org/abs/0803.3295}{{\ttfamily arXiv:0803.3295 [hep-th]}}.

\bibitem{Hartnoll:2008kx}
S.~A. Hartnoll, C.~P. Herzog, and G.~T. Horowitz, ``{Holographic Superconductors},'' \href{http://dx.doi.org/10.1088/1126-6708/2008/12/015}{{\em JHEP} {\bfseries 12} (2008) 015}, \href{http://arxiv.org/abs/0810.1563}{{\ttfamily arXiv:0810.1563 [hep-th]}}.

\bibitem{Basu:2008st}
P.~Basu, A.~Mukherjee, and H.-H. Shieh, ``{Supercurrent: Vector Hair for an AdS Black Hole},'' \href{http://dx.doi.org/10.1103/PhysRevD.79.045010}{{\em Phys. Rev. D} {\bfseries 79} (2009) 045010}, \href{http://arxiv.org/abs/0809.4494}{{\ttfamily arXiv:0809.4494 [hep-th]}}.

\bibitem{Herzog:2008he}
C.~P. Herzog, P.~K. Kovtun, and D.~T. Son, ``{Holographic model of superfluidity},'' \href{http://dx.doi.org/10.1103/PhysRevD.79.066002}{{\em Phys. Rev. D} {\bfseries 79} (2009) 066002}, \href{http://arxiv.org/abs/0809.4870}{{\ttfamily arXiv:0809.4870 [hep-th]}}.

\bibitem{PhysRev.60.356}
L.~Landau, ``Theory of the superfluidity of helium {II},'' \href{https://link.aps.org/doi/10.1103/PhysRev.60.356}{{\em Phys. Rev.} {\bfseries 60} (Aug, 1941) 356--358}.

\bibitem{FEYNMAN195517}
R.~Feynman, \href{http://dx.doi.org/https://doi.org/10.1016/S0079-6417(08)60077-3}{``Chapter ii application of quantum mechanics to liquid helium,''} vol.~1 of {\em Progress in Low Temperature Physics}, pp.~17--53.
\newblock Elsevier, 1955.
\newblock \url{https://www.sciencedirect.com/science/article/pii/S0079641708600773}.

\bibitem{Langer_Fisher}
J.~S. Langer and M.~E. Fisher, ``Intrinsic critical velocity of a superfluid,'' \href{https://link.aps.org/doi/10.1103/PhysRevLett.19.560}{{\em Phys. Rev. Lett.} {\bfseries 19} (Sep, 1967) 560--563}.

\bibitem{Neely_Samson}
T.~W. Neely, E.~C. Samson, A.~S. Bradley, M.~J. Davis, and B.~P. Anderson, ``Observation of vortex dipoles in an oblate bose-einstein condensate,'' \href{https://link.aps.org/doi/10.1103/PhysRevLett.104.160401}{{\em Phys. Rev. Lett.} {\bfseries 104} (Apr, 2010) 160401}.

\bibitem{Varoquaux}
E.~Varoquaux, ``Anderson's considerations on the flow of superfluid helium: Some offshoots,'' \href{https://link.aps.org/doi/10.1103/RevModPhys.87.803}{{\em Rev. Mod. Phys.} {\bfseries 87} (Aug, 2015) 803--854}.

\bibitem{Maldacena:1997re}
J.~M. Maldacena, ``{The Large N limit of superconformal field theories and supergravity},'' \href{http://dx.doi.org/10.4310/ATMP.1998.v2.n2.a1}{{\em Adv. Theor. Math. Phys.} {\bfseries 2} (1998) 231--252}, \href{http://arxiv.org/abs/hep-th/9711200}{{\ttfamily arXiv:hep-th/9711200}}.

\bibitem{Witten:1998qj}
E.~Witten, ``{Anti-de Sitter space and holography},'' \href{http://dx.doi.org/10.4310/ATMP.1998.v2.n2.a2}{{\em Adv. Theor. Math. Phys.} {\bfseries 2} (1998) 253--291}, \href{http://arxiv.org/abs/hep-th/9802150}{{\ttfamily arXiv:hep-th/9802150}}.

\bibitem{Albash:2009iq}
T.~Albash and C.~V. Johnson, ``{Vortex and Droplet Engineering in Holographic Superconductors},'' \href{http://dx.doi.org/10.1103/PhysRevD.80.126009}{{\em Phys. Rev. D} {\bfseries 80} (2009) 126009}, \href{http://arxiv.org/abs/0906.1795}{{\ttfamily arXiv:0906.1795 [hep-th]}}.

\bibitem{Montull:2009fe}
M.~Montull, A.~Pomarol, and P.~J. Silva, ``{The Holographic Superconductor Vortex},'' \href{http://dx.doi.org/10.1103/PhysRevLett.103.091601}{{\em Phys. Rev. Lett.} {\bfseries 103} (2009) 091601}, \href{http://arxiv.org/abs/0906.2396}{{\ttfamily arXiv:0906.2396 [hep-th]}}.

\bibitem{Keranen:2009vi}
V.~Keranen, E.~Keski-Vakkuri, S.~Nowling, and K.~P. Yogendran, ``{Dark Solitons in Holographic Superfluids},'' \href{http://dx.doi.org/10.1103/PhysRevD.80.121901}{{\em Phys. Rev. D} {\bfseries 80} (2009) 121901}, \href{http://arxiv.org/abs/0906.5217}{{\ttfamily arXiv:0906.5217 [hep-th]}}.

\bibitem{Keranen:2009ss}
V.~Keranen, E.~Keski-Vakkuri, S.~Nowling, and K.~P. Yogendran, ``{Inhomogeneous Structures in Holographic Superfluids: I. Dark Solitons},'' \href{http://dx.doi.org/10.1103/PhysRevD.81.126011}{{\em Phys. Rev. D} {\bfseries 81} (2010) 126011}, \href{http://arxiv.org/abs/0911.1866}{{\ttfamily arXiv:0911.1866 [hep-th]}}.

\bibitem{Keranen:2009re}
V.~Keranen, E.~Keski-Vakkuri, S.~Nowling, and K.~P. Yogendran, ``{Inhomogeneous Structures in Holographic Superfluids: II. Vortices},'' \href{http://dx.doi.org/10.1103/PhysRevD.81.126012}{{\em Phys. Rev. D} {\bfseries 81} (2010) 126012}, \href{http://arxiv.org/abs/0912.4280}{{\ttfamily arXiv:0912.4280 [hep-th]}}.

\bibitem{Herzog:2010vz}
C.~P. Herzog, ``{An Analytic Holographic Superconductor},'' \href{http://dx.doi.org/10.1103/PhysRevD.81.126009}{{\em Phys. Rev. D} {\bfseries 81} (2010) 126009}, \href{http://arxiv.org/abs/1003.3278}{{\ttfamily arXiv:1003.3278 [hep-th]}}.

\bibitem{Sonner:2010yx}
J.~Sonner and B.~Withers, ``{A gravity derivation of the Tisza-Landau Model in AdS/CFT},'' \href{http://dx.doi.org/10.1103/PhysRevD.82.026001}{{\em Phys. Rev. D} {\bfseries 82} (2010) 026001}, \href{http://arxiv.org/abs/1004.2707}{{\ttfamily arXiv:1004.2707 [hep-th]}}.

\bibitem{Arean:2010zw}
D.~Arean, P.~Basu, and C.~Krishnan, ``{The Many Phases of Holographic Superfluids},'' \href{http://dx.doi.org/10.1007/JHEP10(2010)006}{{\em JHEP} {\bfseries 10} (2010) 006}, \href{http://arxiv.org/abs/1006.5165}{{\ttfamily arXiv:1006.5165 [hep-th]}}.

\bibitem{Arean:2010wu}
D.~Arean, M.~Bertolini, C.~Krishnan, and T.~Prochazka, ``{Type IIB Holographic Superfluid Flows},'' \href{http://dx.doi.org/10.1007/JHEP03(2011)008}{{\em JHEP} {\bfseries 03} (2011) 008}, \href{http://arxiv.org/abs/1010.5777}{{\ttfamily arXiv:1010.5777 [hep-th]}}.

\bibitem{Keranen:2010sx}
V.~Keranen, E.~Keski-Vakkuri, S.~Nowling, and K.~P. Yogendran, ``{Solitons as Probes of the Structure of Holographic Superfluids},'' \href{http://dx.doi.org/10.1088/1367-2630/13/6/065003}{{\em New J. Phys.} {\bfseries 13} (2011) 065003}, \href{http://arxiv.org/abs/1012.0190}{{\ttfamily arXiv:1012.0190 [hep-th]}}.

\bibitem{Herzog:2011ec}
C.~P. Herzog, N.~Lisker, P.~Surowka, and A.~Yarom, ``{Transport in holographic superfluids},'' \href{http://dx.doi.org/10.1007/JHEP08(2011)052}{{\em JHEP} {\bfseries 08} (2011) 052}, \href{http://arxiv.org/abs/1101.3330}{{\ttfamily arXiv:1101.3330 [hep-th]}}.

\bibitem{Bhattacharya:2011eea}
J.~Bhattacharya, S.~Bhattacharyya, and S.~Minwalla, ``{Dissipative Superfluid dynamics from gravity},'' \href{http://dx.doi.org/10.1007/JHEP04(2011)125}{{\em JHEP} {\bfseries 04} (2011) 125}, \href{http://arxiv.org/abs/1101.3332}{{\ttfamily arXiv:1101.3332 [hep-th]}}.

\bibitem{Bhattacharya:2011tra}
J.~Bhattacharya, S.~Bhattacharyya, S.~Minwalla, and A.~Yarom, ``{A Theory of first order dissipative superfluid dynamics},'' \href{http://dx.doi.org/10.1007/JHEP05(2014)147}{{\em JHEP} {\bfseries 05} (2014) 147}, \href{http://arxiv.org/abs/1105.3733}{{\ttfamily arXiv:1105.3733 [hep-th]}}.

\bibitem{Adams:2012pj}
A.~Adams, P.~M. Chesler, and H.~Liu, ``{Holographic Vortex Liquids and Superfluid Turbulence},'' \href{http://dx.doi.org/10.1126/science.1233529}{{\em Science} {\bfseries 341} (2013) 368--372}, \href{http://arxiv.org/abs/1212.0281}{{\ttfamily arXiv:1212.0281 [hep-th]}}.

\bibitem{Amado:2013aea}
I.~Amado, D.~Are{\'a}n, A.~Jim{\'e}nez-Alba, K.~Landsteiner, L.~Melgar, and I.~Salazar~Landea, ``{Holographic Superfluids and the Landau Criterion},'' \href{http://dx.doi.org/10.1007/JHEP02(2014)063}{{\em JHEP} {\bfseries 02} (2014) 063}, \href{http://arxiv.org/abs/1307.8100}{{\ttfamily arXiv:1307.8100 [hep-th]}}.

\bibitem{Dias:2013bwa}
{\'O}.~J.~C. Dias, G.~T. Horowitz, N.~Iqbal, and J.~E. Santos, ``{Vortices in holographic superfluids and superconductors as conformal defects},'' \href{http://dx.doi.org/10.1007/JHEP04(2014)096}{{\em JHEP} {\bfseries 04} (2014) 096}, \href{http://arxiv.org/abs/1311.3673}{{\ttfamily arXiv:1311.3673 [hep-th]}}.

\bibitem{Sonner:2014tca}
J.~Sonner, A.~del Campo, and W.~H. Zurek, ``{Universal far-from-equilibrium Dynamics of a Holographic Superconductor},'' \href{http://dx.doi.org/10.1038/ncomms8406}{{\em Nature Commun.} {\bfseries 6} (2015) 7406}, \href{http://arxiv.org/abs/1406.2329}{{\ttfamily arXiv:1406.2329 [hep-th]}}.

\bibitem{Ewerz:2014tua}
C.~Ewerz, T.~Gasenzer, M.~Karl, and A.~Samberg, ``{Non-Thermal Fixed Point in a Holographic Superfluid},'' \href{http://dx.doi.org/10.1007/JHEP05(2015)070}{{\em JHEP} {\bfseries 05} (2015) 070}, \href{http://arxiv.org/abs/1410.3472}{{\ttfamily arXiv:1410.3472 [hep-th]}}.

\bibitem{Guo:2018mip}
M.~Guo, E.~Keski-Vakkuri, H.~Liu, Y.~Tian, and H.~Zhang, ``{Dynamical Phase Transition from Nonequilibrium Dynamics of Dark Solitons},'' \href{http://dx.doi.org/10.1103/PhysRevLett.124.031601}{{\em Phys. Rev. Lett.} {\bfseries 124} no.~3, (2020) 031601}, \href{http://arxiv.org/abs/1810.11424}{{\ttfamily arXiv:1810.11424 [hep-th]}}.

\bibitem{Gao:2019baf}
M.~Gao, Y.~Jiao, X.~Li, Y.~Tian, and H.~Zhang, ``{Black and gray solitons in holographic superfluids at zero temperature},'' \href{http://dx.doi.org/10.1007/JHEP05(2019)167}{{\em JHEP} {\bfseries 05} (2019) 167}, \href{http://arxiv.org/abs/1903.12463}{{\ttfamily arXiv:1903.12463 [hep-th]}}.

\bibitem{Li:2019swh}
X.~Li, Y.~Tian, and H.~Zhang, ``{Generation of vortices and stabilization of vortex lattices in holographic superfluids},'' \href{http://dx.doi.org/10.1007/JHEP02(2020)104}{{\em JHEP} {\bfseries 02} (2020) 104}, \href{http://arxiv.org/abs/1904.05497}{{\ttfamily arXiv:1904.05497 [hep-th]}}.

\bibitem{Li:2020omw}
R.~Li, J.~Wang, Y.-Q. Wang, and H.~Zhang, ``{Nonequilibrium dynamical transition process between excited states of holographic superconductors},'' \href{http://dx.doi.org/10.1007/JHEP11(2020)059}{{\em JHEP} {\bfseries 11} (2020) 059}, \href{http://arxiv.org/abs/2008.07311}{{\ttfamily arXiv:2008.07311 [hep-th]}}.

\bibitem{Lan:2020kwn}
S.~Lan, H.~Liu, Y.~Tian, and H.~Zhang, ``{Landau instability and soliton formations},'' \href{http://dx.doi.org/10.1103/g8sg-prdf}{{\em Phys. Rev. D} {\bfseries 112} no.~2, (2025) L021901}, \href{http://arxiv.org/abs/2010.06232}{{\ttfamily arXiv:2010.06232 [hep-th]}}.

\bibitem{Wittmer:2020mnm}
P.~Wittmer, C.-M. Schmied, T.~Gasenzer, and C.~Ewerz, ``{Vortex Motion Quantifies Strong Dissipation in a Holographic Superfluid},'' \href{http://dx.doi.org/10.1103/PhysRevLett.127.101601}{{\em Phys. Rev. Lett.} {\bfseries 127} no.~10, (2021) 101601}, \href{http://arxiv.org/abs/2011.12968}{{\ttfamily arXiv:2011.12968 [hep-th]}}.

\bibitem{Yang:2021ssm}
P.~Yang, X.~Li, and Y.~Tian, ``{Instability of holographic superfluids in optical lattice},'' \href{http://dx.doi.org/10.1007/JHEP11(2021)190}{{\em JHEP} {\bfseries 11} (2021) 190}, \href{http://arxiv.org/abs/2109.09080}{{\ttfamily arXiv:2109.09080 [hep-th]}}.

\bibitem{Yan:2022jfc}
Y.-K. Yan, S.~Lan, Y.~Tian, P.~Yang, S.~Yao, and H.~Zhang, ``{Holographic dissipation prefers the Landau over the Keldysh form},'' \href{http://dx.doi.org/10.1103/PhysRevD.107.L121901}{{\em Phys. Rev. D} {\bfseries 107} no.~12, (2023) L121901}, \href{http://arxiv.org/abs/2207.02814}{{\ttfamily arXiv:2207.02814 [hep-th]}}.

\bibitem{Flory:2022uzp}
M.~Flory, S.~Grieninger, and S.~Morales-Tejera, ``{Critical and near-critical relaxation of holographic superfluids},'' \href{http://dx.doi.org/10.1103/PhysRevD.110.026019}{{\em Phys. Rev. D} {\bfseries 110} no.~2, (2024) 026019}, \href{http://arxiv.org/abs/2209.09251}{{\ttfamily arXiv:2209.09251 [hep-th]}}.

\bibitem{Gouteraux:2022qix}
B.~Gout{\'e}raux, E.~Mefford, and F.~Sottovia, ``{Critical superflows and thermodynamic instabilities in superfluids},'' \href{http://dx.doi.org/10.1103/PhysRevD.108.L081903}{{\em Phys. Rev. D} {\bfseries 108} no.~8, (2023) L081903}, \href{http://arxiv.org/abs/2212.10410}{{\ttfamily arXiv:2212.10410 [hep-th]}}.

\bibitem{Yang:2023vxz}
P.~Yang and Y.~Tian, ``{Supersolidity-related phenomena in holographic superfluid: cnoidal wave},'' \href{http://arxiv.org/abs/2302.09642}{{\ttfamily arXiv:2302.09642 [hep-th]}}.

\bibitem{Wang:2023blh}
D.~Wang, Q.~Pan, C.~Lai, and J.~Jing, ``{Holographic superfluid with excited states},'' \href{http://dx.doi.org/10.1016/j.physletb.2023.138134}{{\em Phys. Lett. B} {\bfseries 845} (2023) 138134}, \href{http://arxiv.org/abs/2309.03012}{{\ttfamily arXiv:2309.03012 [hep-th]}}.

\bibitem{Lan:2023gyc}
S.~Lan, X.~Li, Y.~Tian, P.~Yang, and H.~Zhang, ``{Heating Up Quadruply Quantized Vortices: Splitting Patterns and Dynamical Transitions},'' \href{http://dx.doi.org/10.1103/PhysRevLett.131.221602}{{\em Phys. Rev. Lett.} {\bfseries 131} no.~22, (2023) 221602}, \href{http://arxiv.org/abs/2311.01316}{{\ttfamily arXiv:2311.01316 [cond-mat.quant-gas]}}.

\bibitem{Arean:2023nnn}
D.~Are{\'a}n, B.~Gout{\'e}raux, E.~Mefford, and F.~Sottovia, ``{Hydrodynamics and instabilities of relativistic superfluids at finite superflow},'' \href{http://dx.doi.org/10.1007/JHEP05(2024)272}{{\em JHEP} {\bfseries 05} (2024) 272}, \href{http://arxiv.org/abs/2312.08243}{{\ttfamily arXiv:2312.08243 [hep-th]}}.

\bibitem{Cao:2024irr}
Y.-X. Cao, H.~Zeng, and Z.-Y. Nie, ``{The local thermodynamic instability from negative susceptibility in a holographic superfluid with nonlinear terms},'' \href{http://dx.doi.org/10.1016/j.physletb.2025.139821}{{\em Phys. Lett. B} {\bfseries 869} (2025) 139821}, \href{http://arxiv.org/abs/2409.14407}{{\ttfamily arXiv:2409.14407 [hep-th]}}.

\bibitem{2026SCPMA..6921011Y}
P.~{Yang}, Y.~{Tian}, and M.~{Baggioli}, ``{Dissipation induced elastic-mode instability with topological excitation in holographic non-equilibrium steady cnoidal wave supersolid},'' \href{http://dx.doi.org/10.1007/s11433-025-2820-5}{{\em Science China Physics, Mechanics, and Astronomy} {\bfseries 69} no.~2, (Jan., 2026) 221011}, \href{http://arxiv.org/abs/2410.12437}{{\ttfamily arXiv:2410.12437 [cond-mat.quant-gas]}}.

\bibitem{Wittmer:2024ifm}
P.~Wittmer and C.~Ewerz, ``{Quantum Turbulence in a Three-Dimensional Holographic Superfluid},'' \href{http://arxiv.org/abs/2410.22410}{{\ttfamily arXiv:2410.22410 [hep-th]}}.

\bibitem{An:2024ctq}
Y.~An, B.~Gouteraux, and L.~Li, ``{Uncovering thermodynamic origin of counterflow and coflow instabilities in miscible binary superfluids},'' \href{http://arxiv.org/abs/2411.01972}{{\ttfamily arXiv:2411.01972 [hep-th]}}.

\bibitem{lw69-gp12}
P.~Yang, S.~Lan, Y.~Tian, Y.-K. Yan, and H.~Zhang, ``Vortex shedding patterns in holographic superfluids at finite temperature,'' \href{https://link.aps.org/doi/10.1103/lw69-gp12}{{\em Phys. Rev. D} {\bfseries 112} (Jul, 2025) 026032}.

\bibitem{Jin:2026lzp}
Z.-h. Jin, Y.-p. An, and L.~Li, ``{Bubble dynamics and vortex formation in holographic first-order superfluid phase transitions},'' \href{http://arxiv.org/abs/2604.17216}{{\ttfamily arXiv:2604.17216 [hep-th]}}.

\bibitem{Yan:2026yrv}
C.-X. Yan, H.-R. Chang, M.~Gao, Y.~Tian, and H.~Zhang, ``{Formation of holographic vortex in a rotating shell-shaped superfluid},'' \href{http://arxiv.org/abs/2607.07172}{{\ttfamily arXiv:2607.07172 [hep-th]}}.

\bibitem{Ge:2026nyg}
B.-X. Ge, ``{History-Dependent Mode Selection in a Driven Holographic Superfluid},'' \href{http://arxiv.org/abs/2608.14997}{{\ttfamily arXiv:2608.14997 [hep-th]}}.

\bibitem{An:2026bcw}
Y.-P. An, P.-B. Ding, Z.-H. Jin, and L.~Li, ``{Statistically Steady Holographic Quantum Turbulence: Hyperuniform Vortex Matter and Crossover},'' \href{http://arxiv.org/abs/2608.17012}{{\ttfamily arXiv:2608.17012 [hep-th]}}.

\bibitem{An:2026bnx}
Y.-P. An, L.~Li, M.~Tsubota, S.~Waeber, and H.-B. Zeng, ``{Active normal-fluid feedback in quantum turbulence from holography},'' \href{http://arxiv.org/abs/2609.37269}{{\ttfamily arXiv:2609.37269 [hep-th]}}.

\bibitem{Skufca:2006}
J.~D. Skufca, J.~A. Yorke, and B.~Eckhardt, ``Edge of chaos in a parallel shear flow,'' \href{http://dx.doi.org/10.1103/PhysRevLett.96.174101}{{\em Phys. Rev. Lett.} {\bfseries 96} (2006) 174101}.

\bibitem{Schneider:2007}
T.~M. Schneider, B.~Eckhardt, and J.~A. Yorke, ``Turbulence transition and the edge of chaos in pipe flow,'' \href{http://dx.doi.org/10.1103/PhysRevLett.99.034502}{{\em Phys. Rev. Lett.} {\bfseries 99} (2007) 034502}, \href{http://arxiv.org/abs/nlin/0703067}{{\ttfamily nlin/0703067}}.

\bibitem{Khapko_2016}
T.~Khapko, T.~Kreilos, P.~Schlatter, Y.~Duguet, B.~Eckhardt, and D.~S. Henningson, ``Edge states as mediators of bypass transition in boundary-layer flows,'' \href{http://dx.doi.org/10.1017/jfm.2016.434}{{\em Journal of Fluid Mechanics} {\bfseries 801} (2016) }.

\bibitem{Kerswell_nonlinear_nonmodal}
R.~Kerswell, ``Nonlinear nonmodal stability theory,'' \href{https://www.annualreviews.org/content/journals/10.1146/annurev-fluid-122316-045042}{{\em Annual Review of Fluid Mechanics} {\bfseries 50} no.~Volume 50, 2018, (2018) 319--345}.

\bibitem{CAJones_1982}
C.~A. Jones and P.~H. Roberts, ``Motions in a {B}ose condensate. {I}{V}. {A}xisymmetric solitary waves,'' \href{https://doi.org/10.1088/0305-4470/15/8/036}{{\em Journal of Physics A: Mathematical and General} {\bfseries 15} no.~8, (Aug, 1982) 2599}.

\bibitem{PhysRevLett.119.150403}
N.~Meyer, H.~Proud, M.~Perea-Ortiz, C.~O'Neale, M.~Baumert, M.~Holynski, J.~Kronj{\"a}ger, G.~Barontini, and K.~Bongs, ``Observation of two-dimensional localized {J}ones-{R}oberts solitons in {B}ose-{E}instein condensates,'' \href{http://dx.doi.org/10.1103/PhysRevLett.119.150403}{{\em Phys. Rev. Lett.} {\bfseries 119} (2017) 150403}, \href{http://arxiv.org/abs/1609.08504}{{\ttfamily arXiv:1609.08504 [cond-mat.quant-gas]}}.

\bibitem{PhysRevLett.134.233401}
M.~Baker-Rasooli, T.~Aladjidi, N.~A. Krause, A.~S. Bradley, and Q.~Glorieux, ``Observation of {J}ones-{R}oberts solitons in a paraxial quantum fluid of light,'' \href{http://dx.doi.org/10.1103/PhysRevLett.134.233401}{{\em Phys. Rev. Lett.} {\bfseries 134} (2025) 233401}, \href{http://arxiv.org/abs/2501.08383}{{\ttfamily arXiv:2501.08383}}.

\bibitem{Kerswell_2014}
R.~R. Kerswell, C.~C.~T. Pringle, and A.~P. Willis, ``An optimization approach for analysing nonlinear stability with transition to turbulence in fluids as an exemplar,'' \href{https://doi.org/10.1088/0034-4885/77/8/085901}{{\em Reports on Progress in Physics} {\bfseries 77} no.~8, (Aug, 2014) 085901}.

\bibitem{Carballo:2025ryd}
J.~Carballo, C.~Pantelidou, and B.~Withers, ``Non-modal effects in black hole perturbation theory: Transient superradiance,'' \href{http://dx.doi.org/10.1007/JHEP08(2025)179}{{\em JHEP} {\bfseries 08} (2025) 179}, \href{http://arxiv.org/abs/2503.05871}{{\ttfamily arXiv:2503.05871 [gr-qc]}}.

\bibitem{Choptuik:1993jv}
M.~W. Choptuik, ``Universality and scaling in gravitational collapse of a massless scalar field,'' \href{http://dx.doi.org/10.1103/PhysRevLett.70.9}{{\em Phys. Rev. Lett.} {\bfseries 70} (1993) 9--12}.

\bibitem{Gundlach:2007gc}
C.~Gundlach and J.~M. Mart\'in-Garc\'ia, ``Critical phenomena in gravitational collapse,'' \href{http://dx.doi.org/10.12942/lrr-2007-5}{{\em Living Rev. Rel.} {\bfseries 10} (2007) 5}, \href{http://arxiv.org/abs/0711.4620}{{\ttfamily arXiv:0711.4620 [gr-qc]}}.

\bibitem{Choptuik:1996yg}
M.~W. Choptuik, T.~Chmaj, and P.~Bizon, ``{Critical behavior in gravitational collapse of a Yang-Mills field},'' \href{http://dx.doi.org/10.1103/PhysRevLett.77.424}{{\em Phys. Rev. Lett.} {\bfseries 77} (1996) 424--427}, \href{http://arxiv.org/abs/gr-qc/9603051}{{\ttfamily arXiv:gr-qc/9603051}}.

\bibitem{Krause:2024tua}
N.~A. Krause and A.~S. Bradley, ``{Thermal Decay of Planar Jones-Roberts Solitons},'' \href{http://dx.doi.org/10.1103/PhysRevA.110.053302}{{\em Phys. Rev. A} {\bfseries 110} (2024) 053302}, \href{http://arxiv.org/abs/2408.06532}{{\ttfamily arXiv:2408.06532 [cond-mat.quant-gas]}}.

\bibitem{Moulder:2012}
S.~Moulder, S.~Beattie, R.~P. Smith, N.~Tammuz, and Z.~Hadzibabic, ``Quantized supercurrent decay in an annular {{B}ose-{E}instein} condensate,'' \href{http://dx.doi.org/10.1103/PhysRevA.86.013629}{{\em Phys. Rev. A} {\bfseries 86} (2012) 013629}, \href{http://arxiv.org/abs/1112.0334}{{\ttfamily arXiv:1112.0334 [cond-mat.quant-gas]}}.

\end{thebibliography}\endgroup

\end{document}